\pdfoutput=1
\documentclass[11pt]{article}
\usepackage[margin=1in]{geometry}
\usepackage[T1]{fontenc}
\usepackage[utf8]{inputenc}
\usepackage{lmodern}
\usepackage{amsmath,amssymb,amsthm,mathtools}
\usepackage{enumitem}
\usepackage[hidelinks]{hyperref}
\hypersetup{pdftitle={Approximating Static and Offline Dynamic Minimum Linear Arrangement},pdfauthor={Amirhossein Janfaza, Mahdi Qaempanah}}
\newtheorem{theorem}{Theorem}
\newtheorem{lemma}[theorem]{Lemma}

\newcommand{\E}{\mathbb{E}}
\newcommand{\ind}{\mathbf{1}}
\newcommand{\OPT}{\mathrm{OPT}}
\newcommand{\cL}{\mathcal{L}}
\newcommand{\cI}{\mathcal{I}}
\newcommand{\cC}{\mathcal{C}}
\newcommand{\del}{\mathrm{del}}

\title{Approximating Static and Offline Dynamic Minimum Linear Arrangement}
\author{%
  Amirhossein Janfaza\\
  {\normalsize Independent Researcher}\\
  {\normalsize\href{mailto:amirhosein.janfaza80@gmail.com}{\texttt{amirhosein.janfaza80@gmail.com}}}
  \and
  Mahdi Qaempanah\\
  {\normalsize Politecnico di Milano, Milan, Italy}\\
  {\normalsize\href{mailto:mahdi.qaempanah@mail.polimi.it}{\texttt{mahdi.qaempanah@mail.polimi.it}}}
}
\date{}

\begin{document}
\maketitle

\begin{abstract}
Minimum linear arrangement asks for an ordering of the vertices of a weighted graph that minimizes total weighted edge length. In the offline dynamic problem, the input is a sequence of weighted snapshots on the same vertices, and the output is one order per snapshot. The objective adds the weighted edge lengths in each order and a common price times the distance between successive orders. We give deterministic polynomial-time algorithms with approximation ratios $O(\sqrt{\log n})$ for weighted static minimum linear arrangement and $O(\sqrt{\log n}\,\log^* n)$ for offline dynamic minimum linear arrangement, where $n$ is the number of vertices. The dynamic ratio is independent of the number of snapshots and holds for Kendall distance (minimum number of adjacent swaps) or Spearman footrule distance (sum of absolute changes in vertex positions), with either a free start or a charged move from a prescribed order. We reduce tournament arrangement to signed Min UnCut and round with QuickSort. The static rounding gives an independent proof of the conjecture of Pelsmajer, Schaefer, and \v{S}tefankovi\v{c}.
\end{abstract}

\section{Introduction}

When circuit components occupy equally spaced slots in a row, the length of a wire depends on how many slots separate its endpoints. Choosing the layout to minimize total wire length gives the pairwise case of the placement model of Bhasker and Sahni~\cite[Section~1]{BS87}. In graph terms the problem is \emph{minimum linear arrangement} (MinLA). Each gap in an arrangement defines a cut, and an edge pays its weight at every gap it crosses. MinLA is NP-hard even on simple unweighted graphs~\cite[Theorem~1.5]{GJS76}. Under the Small-Set Expansion Hypothesis it is hard to approximate to any fixed constant factor~\cite[Corollary~3.7 of the full version]{RST12}.

Even et al.~\cite[Section~6.2]{ENRS00} imposed spreading constraints on shortest-path distances to ensure that large vertex sets occupy enough space. Their $O(\log n\log\log n)$ approximation was improved to $O(\log n)$ by Rao and Richa~\cite{RR05}. Feige and Lee~\cite{FL07} and, independently, Charikar et al.~\cite{CHKR10} obtained an $O(\sqrt{\log n}\log\log n)$ approximation using squared Euclidean spreading metrics.

The length of an edge is one plus the number of vertices between its endpoints. Whether a third vertex lies between them is determined by two pairwise comparisons, which are also defined in a tournament. Pelsmajer, Schaefer, and \v{S}tefankovi\v{c}~\cite[Section~6.1]{PSS11} introduced Minimum Tournament Arrangement and conjectured that the minimum is attained by a transitive tournament, which contains a natural linear order. They proved this for complete graphs. Lazarus, Payne, and Richburg~\cite{LPR12} established further cases, including paths, stars, and cycles.

\begin{theorem}[Tournament arrangement]\label{thm:tournament}
Given a tournament $H$ and an undirected graph $G$ on the same vertices with nonnegative rational edge weights, a deterministic polynomial-time algorithm finds an arrangement $\pi$ with $L_G(\pi)\le\Phi_G(H)$, where $\Phi_G(H)$ is the cost of $H$ with respect to $G$. Consequently, $\min_H\Phi_G(H)=\min_\pi L_G(\pi)$.
\end{theorem}

\begin{theorem}[Static minimum linear arrangement]\label{thm:static}
For an undirected graph on $n\ge 2$ vertices with nonnegative rational edge weights, there is a deterministic polynomial-time $O(\sqrt{\log n})$-approximation algorithm for MinLA.
\end{theorem}

When requests change over time, as in track management for stored data~\cite[Section~1]{OPSSS18}, moving items can reduce the cost of serving the next request. In the adjacent-swap model, each swap of neighboring items has the same price. The cost of moving between two permutations is that price times their Kendall distance, the minimum number of adjacent swaps needed to transform one into the other.

Olver et al.~\cite[Theorems~1 and~2]{OPSSS18} gave a randomized $O(\log^2 n)$-approximation for unweighted snapshots with a prescribed start and a unit adjacent-swap price. Bie\'nkowski and Even~\cite{BE24} study the case of one unit-weight edge request per time step, a common movement price, and a free start, and give a deterministic $O(\log n\log\log n)$ guarantee~\cite[Theorem~6]{BE24}. The next theorem treats weighted snapshots and includes a charged prescribed start.

\begin{theorem}[Offline dynamic minimum linear arrangement]\label{thm:dynamic}
Given $T\ge 1$ weighted snapshots on a common set of $n\ge 2$ vertices, with nonnegative rational edge weights and a positive rational common movement price, a deterministic polynomial-time algorithm returns one arrangement per snapshot. For Kendall or Spearman footrule distance and either a free or a charged prescribed start, the algorithm achieves an approximation ratio $O(\sqrt{\log n}\,\log^* n)$ independent of $T$.
\end{theorem}

\paragraph{Concurrent work.} In a preprint posted on December~17, 2026, Denkta\c{s}~\cite{Den26} independently proves the inequality of Theorem~\ref{thm:tournament}, for nonnegative real weights, by repeated single-vertex pivots on the partition used by Ailon, Charikar, and Newman~\cite[Section~3]{ACN08}. That preprint also proves the matrix conjecture of Pelsmajer, Schaefer, and \v{S}tefankovi\v{c}~\cite[Conjecture~6.4]{PSS11}. Our proof of Theorem~\ref{thm:tournament} was found independently and analyzes tournament QuickSort with uniformly random priorities; Section~\ref{sec:shared} uses one priority order for all snapshots of a block. Theorems~\ref{thm:static} and~\ref{thm:dynamic}, the reduction to signed Min UnCut, and the derandomization do not appear in~\cite{Den26}.

\paragraph{Organization.} Section~\ref{sec:prelim} defines both problems and fixes notation. Sections~\ref{sec:static} and~\ref{sec:dynamic} give randomized algorithms that achieve the stated cost bounds in expectation. Appendix~\ref{app:derand} derandomizes the rounding for both settings, and Appendix~\ref{app:signed} gives the deterministic signed Min UnCut solver.

\section{Preliminaries}\label{sec:prelim}

For a positive integer $n$, write $[n]=\{1,\dots,n\}$. We work with an explicitly given vertex set $V$ of size $n$ and fix a reference order $\prec$ on its labels. An \emph{arrangement} of $V$ is a bijection $\pi:V\to[n]$, identified with the permutation that lists the vertices by increasing position. Write $\binom V2$ for the unordered pairs of distinct vertices.

Each rational input value is represented by its numerator and positive denominator in binary. Running times are measured in the standard bit model in terms of the total length of the explicit input.

\paragraph{Static MinLA.} The input is a loopless undirected graph $G=(V,E,w)$ with nonnegative rational edge weights $w_{uv}$. A feasible output is an arrangement $\pi$ of $V$. Its service cost and the optimum are
\begin{equation}\label{eq:minla}
L_G(\pi)=\sum_{\{u,v\}\in E}w_{uv}\,|\pi(u)-\pi(v)|,\qquad \OPT(G)=\min_{\pi:V\to[n]\text{ bijective}}L_G(\pi).
\end{equation}
We can regard absent edges as having weight zero.

\paragraph{Permutation distances.} For two arrangements $\pi,\sigma$ on the same set, an unordered pair $\{u,v\}$ is \emph{discordant} if its order differs in $\pi$ and $\sigma$. The \emph{Kendall distance} $K(\pi,\sigma)$ is the number of discordant pairs, equivalently the minimum number of adjacent swaps taking $\pi$ to $\sigma$. The \emph{Spearman footrule distance} is
\[
F(\pi,\sigma)=\sum_{v\in V}|\pi(v)-\sigma(v)|.
\]
Both are metrics. The Diaconis--Graham inequality~\cite[Theorem~2]{DG77} gives
\begin{equation}\label{eq:dg}
K(\pi,\sigma)\le F(\pi,\sigma)\le 2K(\pi,\sigma).
\end{equation}
We also use $K$ for orders restricted to a common subset, with ranks taken in the restricted orders.

\paragraph{Offline dynamic MinLA.} The input is a sequence of $T\ge 1$ graphs $G_t=(V,E_t,w_t)$ with edge weights as in the static problem, a positive rational common movement price $\gamma$, and a choice of distance $d\in\{K,F\}$. A charged prescribed start additionally specifies an arrangement $\pi_0$. The output is a sequence $\boldsymbol\pi=(\pi_1,\dots,\pi_T)$ of arrangements on $V$. At time $t$ we move to $\pi_t$ and serve $G_t$ in that arrangement. Let $\cI=\{2,\dots,T\}$ for a free start (empty if $T=1$) and $\cI=[T]$ for a charged prescribed start. The service-plus-movement objective and its optimum are
\begin{equation}\label{eq:dynamic}
\cL_d(\boldsymbol\pi)=\sum_{t=1}^{T}L_{G_t}(\pi_t)+\gamma\sum_{t\in\cI}d(\pi_{t-1},\pi_t),\qquad \OPT_d=\min_{\boldsymbol\pi}\cL_d(\boldsymbol\pi).
\end{equation}
In the free-start case the first arrangement can be chosen without a movement charge. With a charged prescribed start the $t=1$ term charges the move from the given $\pi_0$. We use the same convention within a block of snapshots, with times reindexed.

Unless indicated otherwise, $\log$ is binary. For $x\ge1$, let $\log^*x$ be the least $j\ge0$ for which $j$ successive applications of $\log$ take $x$ to a value at most $1$. For $n=1$, the unique arrangement has zero cost in each problem.

\section{Static Minimum Linear Arrangement}\label{sec:static}

\subsection{Reduction to Minimum Tournament Arrangement}\label{sec:tournament}

A \emph{tournament} $H$ on $V$ orients every pair in $\binom V2$. Write $H[S]$ for the tournament induced by $S\subseteq V$. For distinct vertices $u,v$, define the tournament length $h_H(u,v)$ as one plus the number of directed two-edge paths between them in either direction. The cost $\Phi_G(H)$ of $H$ with respect to $G$ is the weighted sum of these lengths over the edges of $G$.
\begin{equation}\label{eq:tournament-cost}
\begin{aligned}
h_H(u,v)&=1+\bigl|\{z\in V\setminus\{u,v\}: u\to z\to v\text{ or }v\to z\to u\text{ in }H\}\bigr|,\\
\Phi_G(H)&=\sum_{\{u,v\}\in E}w_{uv}\,h_H(u,v).
\end{aligned}
\end{equation}
Minimizing $\Phi_G$ gives the weighted version of Minimum Tournament Arrangement~\cite[Section~6.1]{PSS11}. An arrangement $\pi$ induces the transitive tournament $H_\pi$ with $u\to v$ exactly when $\pi(u)<\pi(v)$. The intermediate vertices in~\eqref{eq:tournament-cost} are then exactly the vertices strictly between $u$ and $v$, so $h_{H_\pi}(u,v)=|\pi(u)-\pi(v)|$ and $\Phi_G(H_\pi)=L_G(\pi)$. The pair-comparison expression for this length also occurs in linear-ordering formulations of MinLA~\cite[Section~1.5]{Sei10}.

We use tournament QuickSort~\cite[Section~3]{ACN08}. Given a nonempty set $S$, a pivot $p\in S$ splits $S\setminus\{p\}$ into $L_p=\{z\in S:z\to p\}$ and $R_p=\{z\in S:p\to z\}$. Recursively order $L_p$, output $p$, then recursively order $R_p$. An empty set gives the empty order. For a priority order $\rho$ on $V$, let $Q_\rho(H[S])$ be the output obtained by using the earliest label in $\rho$ as pivot in each recursive set. A uniform $\rho$ gives a uniform first pivot and, conditional on that pivot, uniform relative priorities in each child.

Let $d_S^-(u)$ and $d_S^+(u)$ be the indegree and outdegree of $u$ in $H[S]$, and let $r_S(u)$ denote the rank of $u$ in $Q_\rho(H[S])$.

The expected-rank identity below is the singleton case of the bipartite loss identity of Ailon and Mohri~\cite[Theorem~2]{AM10}.

\begin{lemma}[Expected rank]\label{lem:rank}
For a uniform priority order $\rho$ and $u\in S$, $\E[r_S(u)]=1+d_S^-(u)$.
\end{lemma}

\begin{proof}
Induct on $|S|$. The claim holds for a singleton, whose only vertex has rank one and indegree zero. Let $A$ and $B$ be the predecessors and successors of $u$ in $H[S]$, respectively, and write $m=1+d_S^-(u)=1+|A|$. Let $P$ be the first pivot. If $P=u$, the split places exactly the vertices of $A$ before $u$, so its rank is $m$.

If $P=p\in A$, then $u\in R_p$. Every vertex in $L_p$ and the pivot $p$ precede $u$. Within $R_p$, the induction hypothesis gives $|A\cap R_p|$ as the expected number of vertices before $u$, since the relative priorities in the child are uniform. Every vertex of $A$ belongs to $L_p$, $\{p\}$, or $R_p$, so
\[
\E[r_S(u)\mid P=p]-m=|L_p|+1+|A\cap R_p|-|A|=|\{z\in B:z\to p\}|.
\]

If $P=p\in B$, then $u\in L_p$, the first part of the order. By induction its expected rank in this child is $1+|A\cap L_p|$. The vertices of $A$ omitted from the child are exactly those to which $p$ points, so
\[
\E[r_S(u)\mid P=p]-m=|A\cap L_p|-|A|=-|\{z\in A:p\to z\}|.
\]
Each arc from $B$ to $A$ therefore contributes $+1$ when its head is the pivot and $-1$ when its tail is the pivot. These terms cancel when summed over the pivots, and the pivot $u$ contributes zero. Since $P$ is uniform on $S$, the law of total expectation gives $\E[r_S(u)]=m$.
\end{proof}

\begin{lemma}[Expected distance]\label{lem:distance}
For any induced tournament $H[S]$, distinct $u,v\in S$, and a uniform priority order $\rho$,
\[
\E\bigl[|r_S(u)-r_S(v)|\bigr]\le h_{H[S]}(u,v).
\]
\end{lemma}

\begin{proof}
Induct on $|S|$, with the claim vacuous for $|S|\le1$. Partition $S\setminus\{u,v\}$ into the common predecessors $A$, the common successors $B$, and the sets
\[
C=\{z\in S\setminus\{u,v\}:u\to z\to v\},\qquad D=\{z\in S\setminus\{u,v\}:v\to z\to u\}.
\]
Call the vertices of $K=C\cup D$ \emph{separators}, and write $h=h_{H[S]}(u,v)=1+|K|$. For disjoint sets $X,Y\subseteq S$, let $e(X,Y)$ count the arcs from $X$ to $Y$.

Let $P$ be the first pivot and $\Delta=|r_S(u)-r_S(v)|$. For $p\in A\cup B$, let $S_p$ be the child containing both endpoints. Their ranks acquire the same offset in $S$, so $\Delta$ is their distance within $S_p$. Conditional on $P=p$, the relative priorities in $S_p$ are uniform. Thus the induction hypothesis gives $\E[\Delta\mid P=p]\le h_{H[S_p]}(u,v)$.

\emph{Pivots in $A$ or $B$.} If $p\in A$, both endpoints enter $R_p$, and the separators excluded from that child are those with an arc into $p$. Thus $h_{H[S_p]}(u,v)=h-e(K,\{p\})$. If $p\in B$, both endpoints enter $L_p$, and the excluded separators are those with an arc from $p$. Thus $h_{H[S_p]}(u,v)=h-e(\{p\},K)$. The total deduction from $h$ over these pivots is $e(K,A)+e(B,K)$.

\emph{Pivots in $C$ or $D$.} If $p\in C$, set $(a,b)=(u,v)$. If $p\in D$, set $(a,b)=(v,u)$. In both cases $a\in L_p$ and $b\in R_p$. The vertices between them are the pivot itself, the vertices after $a$ in $L_p$, and the vertices before $b$ in $R_p$. Adding one to their expected number and applying Lemma~\ref{lem:rank} gives
\[
\E[\Delta\mid P=p]=2+d_{L_p}^+(a)+d_{R_p}^-(b).
\]
Each of the other $|K|-1$ separators belongs to one child and contributes at most one to the degree counts. A vertex of $A$ points to both endpoints, so it contributes exactly when it belongs to $R_p$, which counts the arcs from $p$ to $A$. A vertex of $B$ receives an arc from each endpoint, so it contributes exactly when it belongs to $L_p$, which counts the arcs from $B$ to $p$. Hence
\[
\E[\Delta\mid P=p]\le h+e(\{p\},A)+e(B,\{p\}).
\]
The extra terms sum to $e(C,A)+e(B,C)$ over $C$ and to $e(D,A)+e(B,D)$ over $D$. Together they total $e(K,A)+e(B,K)$, which cancels the deductions at pivots in $A$ and $B$.

\emph{Endpoint pivots.} At pivot $u$, if $v\in R_u$ then the expected distance is $1+d_{R_u}^-(v)$ by Lemma~\ref{lem:rank}, since the vertices between the endpoints are those before $v$ in $R_u$. The degree counts the vertices of $C$. If $v\in L_u$, then the vertices between the endpoints are those after $v$ in $L_u$, so the expected distance is $1+d_{L_u}^+(v)$, with the degree counting $D$. Thus $\E[\Delta\mid P=u]\le h$, and the same argument interchanging $u$ and $v$ gives $\E[\Delta\mid P=v]\le h$.

Let $\theta=e(K,A)+e(B,K)$. Averaging over the uniform pivot and using the induction bound gives the first inequality. The pivot estimates give the second.
\begin{equation}\label{eq:distance-average}
\begin{aligned}
\E[\Delta]&\le\frac1{|S|}\Biggl(\sum_{p\in A\cup B}h_{H[S_p]}(u,v)+\sum_{p\in K\cup\{u,v\}}\E[\Delta\mid P=p]\Biggr)\\
&\le\frac{\bigl((|A|+|B|)h-\theta\bigr)+\bigl((|K|+2)h+\theta\bigr)}{|S|}=h.
\end{aligned}
\end{equation}
\end{proof}

\begin{proof}[Expected-cost guarantee for Theorem~\ref{thm:tournament}]
Choose $\rho$ uniformly and return $Q_\rho(H)$. Summing Lemma~\ref{lem:distance} over the edges with their nonnegative weights gives
\begin{equation}\label{eq:static-rounding}
\E_\rho\bigl[L_G(Q_\rho(H))\bigr]\le\Phi_G(H).
\end{equation}
Sampling uniform priorities takes polynomial expected bit time, and rounding uses at most $n$ pivots. Some arrangement in the support has cost at most $\Phi_G(H)$, so $\OPT(G)\le\min_H\Phi_G(H)$. The construction of a transitive tournament from an arrangement gives the reverse inequality.
\end{proof}

For unit weights the objectives are exactly those of Pelsmajer, Schaefer, and \v{S}tefankovi\v{c}~\cite[Conjecture~6.1]{PSS11}. The equality proves their conjecture for all simple graphs (see also the concurrent work of Denkta\c{s}~\cite{Den26}). Theorem~\ref{thm:tournament} also gives the equality for nonnegative rational weights.

\subsection{Reduction to signed Min UnCut and approximation}\label{sec:signed}

Use a bit $x_{\{u,v\}}$ for each unordered pair, equal to one if $u\to v$ for $u\prec v$. For any ordered pair of distinct vertices, define $x_H(u,v)=\ind\{u\to v\text{ in }H\}$ and $\epsilon(u,v)=\ind\{v\prec u\}$. Then $x_H(u,v)=x_{\{u,v\}}\oplus\epsilon(u,v)$, where $\oplus$ denotes addition modulo two. Every assignment of the unordered-pair bits specifies a tournament. For $\{u,v\}\in E$ and $z\in V\setminus\{u,v\}$, the vertex $z$ adds one to $h_H(u,v)-1$ exactly when $x_H(u,z)\ne x_H(v,z)$. We therefore introduce the constraint
\begin{equation}\label{eq:service-constraint}
x_{\{u,z\}}\oplus x_{\{v,z\}}=\epsilon(u,z)\oplus\epsilon(v,z)\quad\text{of weight }w_{uv}.
\end{equation}

View the comparison variables as vertices of a graph, and put them on the two sides of a cut according to their assigned bits. A constraint $x_i\oplus x_j=b$ of nonnegative rational weight $c$ corresponds to an edge between the two variables. A constraint with $b=1$ asks for different bits and incurs penalty $c$ when its edge is uncut. The graph formulation of weighted Min UnCut uses only this type of constraint. A constraint with $b=0$ asks for equal bits and incurs penalty $c$ when its edge is cut. In \emph{signed Min UnCut} on $q$ variables, both types are allowed and the objective is to minimize the total violated weight. This is the constraint form of Min UnCut in Agarwal et al.~\cite[Definition~2]{ACMM05}; we write \emph{signed} to stress that both parities occur.

Let $P_G(H)$ be the total violated weight under the assignment corresponding to $H$, and let $W_G=\sum_{\{u,v\}\in E}w_{uv}$. Each violated constraint in~\eqref{eq:service-constraint} charges $w_{uv}$ for a directed two-edge path through $z$, so
\begin{equation}\label{eq:baseline}
\Phi_G(H)=W_G+P_G(H).
\end{equation}
Because $W_G$ depends only on $G$, minimizing the signed penalty is equivalent to minimizing the tournament cost.

Agarwal et al.~\cite[Theorem~2.1]{ACMM05} give a randomized $O(\sqrt{\log q})$-approximation for unweighted signed Min UnCut. Arora and Kale~\cite[Section~4.5, Theorem~9 in the author version]{AK16} obtain the same factor for capacitated symmetric cuts. We use the unweighted theorem with a polynomial-size weight reduction to obtain an expected bound for binary rational inputs.

\begin{lemma}[Randomized signed approximation]\label{lem:signed-random}
For signed Min UnCut on $q\ge2$ Boolean variables with nonnegative rational weights, a randomized polynomial-time algorithm returns an assignment whose expected violated weight is at most $O(\sqrt{\log q})$ times the optimum.
\end{lemma}

\begin{proof}
With integer weights, replace each constraint of weight $c$ by $c$ copies of unit weight. To make the copies distinct, encode each copy of $x_i\oplus x_j=b$ by $x_i\oplus y=0$ and $y\oplus x_j=b$, using a fresh bit $y$ for that copy. Setting $y=x_i$ gives zero violations if the original parity holds and one otherwise. Whenever both unit constraints hold, their XOR gives the original parity. Thus each original assignment extends to a unit-weight assignment of the same cost, and restricting any unit-weight assignment to the original bits gives a weighted cost no larger than its unit cost. The unweighted signed Min UnCut algorithm of Agarwal et al.\ applies to this construction. Directly making $c$ copies can take exponential space in the binary encoding of $c$.

For the given input, merge constraints with the same endpoints and parity by adding their weights. Discard zero weights and set aside the constant penalties from constraints whose endpoints coincide. Clear denominators to obtain $m=O(q^2)$ constraints with positive integer weights of total $U$. Check by parity propagation whether all the remaining constraints can be satisfied, and return a satisfying assignment if one exists. Otherwise their optimum $P^*$ satisfies $1\le P^*\le U$.

For any list of at most $m$ weighted constraints, let $P(x)$ be its penalty at assignment $x$. Choose a scale $\eta>0$, replace each weight $c$ by $\lceil c/\eta\rceil$, and use that many unit copies. Write $C_\eta(x)$ for the minimum number of unit violations over the auxiliary bits for the fixed assignment $x$. A violated constraint of weight $c$ contributes $\lceil c/\eta\rceil$ to $C_\eta(x)$. Since $c\le\eta\lceil c/\eta\rceil\le c+\eta$, summing over the violated constraints gives
\[
P(x)\le\eta\,C_\eta(x)\le P(x)+m\eta.
\]
In particular, if $P_{\min}=\min_xP(x)$ and $C_{\min}=\min_xC_\eta(x)$, then $P_{\min}\le\eta C_{\min}\le P_{\min}+m\eta$. If the solver returns an assignment with $s\le\alpha C_{\min}$ unit violations, its restriction $x$ has $C_\eta(x)\le s$. Its weighted penalty is therefore at most $\eta s\le\alpha(P_{\min}+m\eta)$.

The choice $\eta=P^*/m$ would make the rounding error at most $P^*$. Since $P^*$ is unknown, use the comparable scale $\eta=B/m$ for trial budgets $B=1,2,4,\dots$. Stop after trying the first budget that reaches or exceeds $U$. The smallest trial budget $B_*$ at least $P^*$ exists because $P^*\le U$. If $B_*>1$, the preceding budget $B_*/2$ is below $P^*$. If $B_*=1$, then $P^*=1$. Thus $P^*\le B_*<2P^*$.

At scale $\eta=B/m$, a constraint of weight $c\le B$ creates at most $m$ copies. To enforce this size bound, require every constraint heavier than $B$ to be satisfied and skip the trial if these parities are inconsistent. At $B=B_*$, every optimum satisfies these constraints, since violating one would already cost more than $P^*$.

Form a graph on all the original Boolean variables using only constraints of weight greater than $B$ as edges. For each such constraint $x_i\oplus x_j=b$, add an edge $ij$ labeled $b$. Choose one variable $x_r$ as the representative of each connected component of this graph. A variable with no incident edge in this graph forms a singleton component and is its own representative. For each variable $x_i$ in that component, let $\delta_i$ be the XOR of the labels along a path from $r$ to $i$, with $\delta_r=0$. This offset is independent of the path because, in any satisfying assignment, the XOR along that path equals $x_r\oplus x_i$.

A choice of representative bits lifts to an assignment of all original variables by setting
\[
x_i=x_r\oplus\delta_i.
\]
Thus $x_i$ agrees with $x_r$ if $\delta_i=0$ and has the opposite value if $\delta_i=1$. For each required edge $ij$ labeled $b$, the offsets satisfy $\delta_i\oplus\delta_j=b$. The representative bit cancels in $x_i\oplus x_j$, so the lift satisfies the required constraint for either value of that bit.

Substituting the expressions for $x_i$ and $x_j$ turns a constraint $x_i\oplus x_j=b$ into $x_r\oplus x_s=b\oplus\delta_i\oplus\delta_j$, where $x_r$ and $x_s$ are their representatives. If $r=s$, the left side is zero, so the constraint is either always satisfied or always violated. Let $F_B$ be the total weight of these fixed violations. The constraints between distinct representatives have weights at most $B$. Apply the rounding and copy construction to these constraints.

There are at most $m^2$ copies at each consistent trial, so the unweighted instance has $O(q+m^2)$ variables and constraints. On each nonempty unweighted instance, call the algorithm of Agarwal et al.\ as a black box. Each call returns an $\alpha$-approximation with at least a constant probability, where $1\le\alpha=O(\sqrt{\log(q+m^2)})=O(\sqrt{\log q})$. Make $O(\log(m+1))$ independent calls so the probability of no successful call for that trial is at most $1/(m+1)$. Lift the returned representative assignments, include an arbitrary lift for every consistent trial, and return the candidate of least weighted penalty.

At $B=B_*$, the optimum penalty on the constraints between representatives is $P^*-F_B$. If there are no such constraints, the arbitrary lift is optimal. Otherwise, let $\mathcal E$ be the event that at least one solver call succeeds at this trial. On $\mathcal E$, the rounding bound with $m\eta=B$ gives a lifted candidate of cost at most
\[
F_B+\alpha(P^*-F_B+B)\le\alpha(P^*+B).
\]
The arbitrary lift at this trial satisfies all constraints heavier than $B$. It can violate at most $m$ constraints, each of weight at most $B$, so its cost is at most $mB$.

Let $Z$ be the penalty of the returned candidate on the integer-weight instance. Since the algorithm returns the cheapest candidate over all trials, $Z\le\alpha(P^*+B)$ on $\mathcal E$ and $Z\le mB$ on $\mathcal E^c$. Using $\Pr(\mathcal E^c)\le1/(m+1)$ and $B<2P^*$, we obtain
\begin{align*}
\E[Z]&=\E[Z\ind\{\mathcal E\}]+\E[Z\ind\{\mathcal E^c\}]\\
&\le\Pr(\mathcal E)\,\alpha(P^*+B)+\Pr(\mathcal E^c)\,mB\\
&\le\alpha(P^*+B)+\frac{mB}{m+1}\\
&\le\alpha(P^*+B)+B\le(3\alpha+2)P^*.
\end{align*}
Since $\alpha=O(\sqrt{\log q})$, the expected penalty is at most $O(\sqrt{\log q})P^*$. Undoing the scaling and restoring the constant penalties preserve the factor. The common denominator, scaled weights, and $U$ have polynomial bit length, so the $O(1+\log U)$ trials and their polynomial-size solver calls take polynomial time.
\end{proof}

\begin{proof}[Randomized algorithm for Theorem~\ref{thm:static}]
For $n\le2$, any arrangement is optimal. Otherwise~\eqref{eq:service-constraint} has $q=\binom n2$ variables and at most $|E|(n-2)$ constraints. Lemma~\ref{lem:signed-random} gives a random tournament $H$ with $\E[P_G(H)]\le\alpha\min_{H'}P_G(H')$ for $1\le\alpha=O(\sqrt{\log n})$. Since $W_G\ge0$,~\eqref{eq:baseline} gives $\E[\Phi_G(H)]\le\alpha\min_{H'}\Phi_G(H')$. Draw uniform priorities independently of $H$ and apply~\eqref{eq:static-rounding} conditional on $H$. The law of total expectation and the tournament optimum equality give $\E[L_G(\pi)]\le\alpha\OPT(G)$. Both stages take polynomial expected time.
\end{proof}

\section{Offline Dynamic Minimum Linear Arrangement}\label{sec:dynamic}

Following Bie\'nkowski and Even~\cite[Section~3]{BE24} and Olver et al.~\cite{OPSSS18}, the input can be represented by a weighted time-expanded graph. For each $t\in[T]$, the time slice $V^t$ contains a copy $v^t=(v,t)$ of each $v\in V$. A service edge $\{u^t,v^t\}$ within $V^t$ has weight $w_t(\{u,v\})$ for each $\{u,v\}\in E_t$. For each $v\in V$ and $t\in\cI$, the consecutive copies $v^{t-1},v^t$ are joined by a migration edge of weight $\gamma$. For a charged prescribed start we add $V^0$, with positions fixed by $\pi_0$ and no service edges. Place each $v^t$ at the position $\pi_t(v)$ on the line. Service lengths yield $\sum_tL_{G_t}(\pi_t)$, and the lengths of the migration edges between $V^{t-1}$ and $V^t$ sum to $\sum_{v\in V}|\pi_{t-1}(v)-\pi_t(v)|=F(\pi_{t-1},\pi_t)$. Thus weighted total edge length in this graph is exactly $\cL_F$. For Kendall movement, the reduction below tracks a time-indexed comparison bit $x_{t,\{u,v\}}$ for each unordered pair in each slice. A change in a comparison between adjacent slices contributes one unit of Kendall distance. This lets us use a tournament in each slice and price movement directly in signed Min UnCut.

The algorithm has three steps. Section~\ref{sec:compression} groups the snapshots into blocks of at most $n^2$ aggregate snapshots, at the loss of a constant factor. This keeps the number of signed variables in a block polynomial in $n$, which is why the final ratio does not depend on $T$. Section~\ref{sec:trajectories} reduces each block to the choice of one tournament per aggregate snapshot and solves the resulting signed Min UnCut instance. Section~\ref{sec:shared} rounds all tournaments of a block with one shared priority order. The service cost is then controlled by~\eqref{eq:static-rounding}. The movement is controlled by a stability estimate for QuickSort: reversing a single arc changes the output by $O(1+\log^*n)$ expected inversions.

\subsection{Preprocessing and time compression}\label{sec:compression}

For $n\le2$ the service cost of each snapshot is independent of the order, so a constant trajectory is optimal. For $n\ge3$, let $W_t=\sum_{e\in E_t}w_t(e)$, $U_0=0$, $U_t=\sum_{i=1}^tW_i$, and $W=U_T$. If $W=0$, a constant trajectory also has optimal cost zero. In either case use the prescribed arrangement when there is one. We henceforth assume $n\ge3$ and $W>0$.

Blocking by service weight extends the request-count block reductions in~\cite[Lemma~1]{OPSSS18} and~\cite[Theorem~6]{BE24}. Assign time $t$ to group $g_t$ and block $b_t$, where
\begin{equation}\label{eq:groups}
g_t=\left\lfloor\frac{U_{t-1}}{\gamma}\right\rfloor,\qquad b_t=\left\lfloor\frac{g_t}{n^2}\right\rfloor.
\end{equation}
Both indices are nondecreasing in $t$, so every group and every block is an interval of consecutive times. For a group $[a,b]$, the equality $g_a=g_b$ bounds the service weight before its last time:
\begin{equation}\label{eq:group-weight}
\sum_{t=a}^{b-1}W_t=U_{b-1}-U_{a-1}<\gamma.
\end{equation}
The weight $W_b$ of the last time is not bounded. For each group, sum its edge weights over its times to form one aggregate snapshot. A block is the sequence of aggregate snapshots of its groups, kept in their original order. Every block contains at most $n^2$ groups. The first block inherits the chosen start convention, including $\pi_0$ in the charged case. Each subsequent block has a free start. For a block $\beta$ and $d\in\{K,F\}$, write $\cL_{d,\beta}$ for the objective~\eqref{eq:dynamic} on its aggregate snapshots, with its own start convention, and $\OPT_{d,\beta}$ for its optimum.

\begin{lemma}[Time compression]\label{lem:compression}
The blocks satisfy the following two properties.
\begin{enumerate}[label=(\alph*),nosep]
\item Let $\boldsymbol\pi$ be any trajectory for the original instance, with service cost $S=\sum_{t=1}^TL_{G_t}(\pi_t)$ and priced Kendall movement $M=\gamma\sum_{t\in\cI}K(\pi_{t-1},\pi_t)$. Then $\sum_\beta\OPT_{K,\beta}\le S+3M$.
\item Let $\boldsymbol\pi^\beta$ be a trajectory for each block $\beta$, and let $\hat{\boldsymbol\pi}$ repeat each aggregate arrangement at all original times of its group. Then $\cL_d(\hat{\boldsymbol\pi})\le\sum_\beta\cL_{d,\beta}(\boldsymbol\pi^\beta)+W$ for $d\in\{K,F\}$, and $W\le\OPT_K\le\OPT_F$.
\end{enumerate}
\end{lemma}

\begin{proof}
(a) For a group $[a,b]$, assign the last arrangement $\pi_b$ to its aggregate snapshot, and let $\boldsymbol\pi^\beta$ be the resulting trajectory of each block $\beta$. Service cost is linear in the edge weights, so the aggregate snapshot costs $\sum_{t=a}^bL_{G_t}(\pi_b)$. For $t\in[a,b]$ and each edge $\{u,v\}$, the triangle inequality gives
\[
|\pi_b(u)-\pi_b(v)|-|\pi_t(u)-\pi_t(v)|\le|\pi_b(u)-\pi_t(u)|+|\pi_b(v)-\pi_t(v)|.
\]
Summing over the edges of $G_t$ gives $L_{G_t}(\pi_b)\le L_{G_t}(\pi_t)+W_tF(\pi_t,\pi_b)$, and there is no extra service at $t=b$. By~\eqref{eq:group-weight}, the triangle inequality for $F$, and~\eqref{eq:dg}, the extra service of the group is at most
\[
\sum_{t=a}^{b-1}W_tF(\pi_t,\pi_b)\le\gamma\max_{a\le t<b}F(\pi_t,\pi_b)\le\gamma\sum_{t=a+1}^bF(\pi_{t-1},\pi_t)\le2\gamma\sum_{t=a+1}^bK(\pi_{t-1},\pi_t).
\]
This controls the service increase even if the last snapshot in the group alone has weight greater than $\gamma$. The transitions inside different groups are disjoint and lie in $\cI$, so the extra service over all groups is at most $2M$.

Next consider the movement of the trajectories $\boldsymbol\pi^\beta$. If $[a,b]$ and $[b+1,b']$ are consecutive groups of one block, the triangle inequality for $K$ gives $K(\pi_b,\pi_{b'})\le\sum_{t=b+1}^{b'}K(\pi_{t-1},\pi_t)$. With a charged start, the first group $[1,b]$ is charged $K(\pi_0,\pi_b)\le\sum_{t=1}^bK(\pi_{t-1},\pi_t)$. Movement across block boundaries is not charged, because every block after the first has a free start. The ranges of transitions used here are disjoint, so the total priced movement of the $\boldsymbol\pi^\beta$ is at most $M$. Adding service and movement gives $\sum_\beta\OPT_{K,\beta}\le\sum_\beta\cL_{K,\beta}(\boldsymbol\pi^\beta)\le S+2M+M$.

(b) Repetition preserves service exactly, again by linearity in the weights, and contributes no movement within groups. Within each block it reproduces the movement charged by $\cL_{d,\beta}$, including the prescribed first transition. The remaining transitions of $\hat{\boldsymbol\pi}$ join the last time of a nonempty block to the first time of the next nonempty block. Such a join costs at most $\gamma n^2$, since $K\le\binom n2$ and $F\le2K$. The first block index is zero and the last is $b_T\le g_T/n^2\le W/(\gamma n^2)$. Even if indices are skipped, the number of joins is at most $b_T$, so their total cost is at most $W$. Finally, every edge has length at least one in an arrangement, so every trajectory has service cost at least $W$. Hence $W\le\OPT_K$, and $\OPT_K\le\OPT_F$ follows termwise from~\eqref{eq:dg}.
\end{proof}

All sums, floors, and comparisons in~\eqref{eq:groups} can be computed on the explicit sequence by rational arithmetic of polynomial bit length. Only nonempty groups and blocks are stored, so there are at most $T$ of each. This compression applies to arbitrary positive rational $\gamma$, arbitrary nonnegative rational service weights, and arbitrary explicit $T$.

\subsection{Reduction to tournament trajectories}\label{sec:trajectories}

Consider one block $\beta$, reindex its times as $1,\dots,\ell$ with $\ell\le n^2$, and denote its aggregate snapshots again by $G_t$. Let $\cI$ be the transition set of its start convention. Choose a tournament $H_t$ on $V$ at each time. For tournaments $H,H'$, write $\Delta(H,H')$ for the number of unordered pairs whose arcs have opposite orientations in $H$ and $H'$. The tournament trajectory objective is
\begin{equation}\label{eq:trajectory}
\cC(H_1,\dots,H_\ell)=\sum_{t=1}^\ell\Phi_{G_t}(H_t)+\gamma\sum_{t\in\cI}\Delta(H_{t-1},H_t),
\end{equation}
where, in the charged case, $H_0=H_{\pi_0}$ is fixed.

For any arrangement trajectory $\boldsymbol\pi$ of the block, the transitive tournaments $H_{\pi_t}$ have the same service costs, $\Phi_{G_t}(H_{\pi_t})=L_{G_t}(\pi_t)$, by Section~\ref{sec:tournament}. Their arc disagreements are exactly the discordant pairs, $\Delta(H_{\pi_{t-1}},H_{\pi_t})=K(\pi_{t-1},\pi_t)$, including those with the prescribed $H_{\pi_0}$ if present. Thus $\cC(H_{\pi_1},\dots,H_{\pi_\ell})=\cL_{K,\beta}(\boldsymbol\pi)$, and with~\eqref{eq:dg},
\begin{equation}\label{eq:trajectory-lower}
\min\cC\le\OPT_{K,\beta}\le\OPT_{F,\beta}.
\end{equation}

Make a copy $x_{t,e}$ of each unordered-pair bit of Section~\ref{sec:signed} for each time $t\in[\ell]$, and add the service constraints~\eqref{eq:service-constraint} of $G_t$ on the bits of time $t$. For $t\in\cI$ with $t\ge2$ and each $e\in\binom V2$, add the equality $x_{t-1,e}\oplus x_{t,e}=0$ of weight $\gamma$. The violated weight of these equalities at transition $t$ is exactly $\gamma\Delta(H_{t-1},H_t)$. For a charged start use one extra anchor bit $a$. For each pair $e=\{u,v\}$ with $u\prec v$, let $b_e=\ind\{\pi_0(u)<\pi_0(v)\}$ and add the constraint $x_{1,e}\oplus a=b_e$ of weight $\gamma$. Every constraint is a parity of two bits, so complementing every bit (including $a$) preserves the status of all constraints. We may therefore normalize $a=0$, at which point the anchor constraints charge exactly the arc disagreements between $H_1$ and $H_0$. Conversely, every tournament trajectory gives an assignment by setting $a=0$ when present. If $P_\beta(H_1,\dots,H_\ell)$ denotes the total violated weight, then~\eqref{eq:baseline} at each time gives
\begin{equation}\label{eq:trajectory-baseline}
\cC(H_1,\dots,H_\ell)=\sum_{t=1}^\ell W_{G_t}+P_\beta(H_1,\dots,H_\ell).
\end{equation}
Because the service baseline does not depend on the tournaments, minimizing $P_\beta$ is equivalent to minimizing $\cC$. The instance has at most $n^2\binom n2+1\le n^4$ variables, including the possible anchor, and polynomially many constraints.

\subsection{Shared-priority rounding}\label{sec:shared}

Apply Lemma~\ref{lem:signed-random} to the signed instance of a block, with $q\le n^4$. Let $1\le\alpha=O(\sqrt{\log n})$ be its expected factor. Adding the nonnegative baseline in~\eqref{eq:trajectory-baseline} preserves the factor, and~\eqref{eq:trajectory-lower} then shows that the resulting random tournament trajectory satisfies
\begin{equation}\label{eq:trajectory-approx}
\E[\cC(H_1,\dots,H_\ell)]\le\alpha\min\cC\le\alpha\OPT_{K,\beta}.
\end{equation}

\paragraph{Shared priorities.} Draw one uniform priority order $\rho$ on $V$, independently of the signed solver, and round every $H_t$ in the block to $\pi_t=Q_\rho(H_t)$ using the QuickSort of Section~\ref{sec:tournament}. Identical tournaments yield identical arrangements. A transitive tournament satisfies $Q_\rho(H_\pi)=\pi$ for every $\rho$, because every pivot partitions the transitive order at its own position. In particular the prescribed start is retained under shared rounding: $\pi_0=Q_\rho(H_0)$. The service cost of each snapshot is controlled by~\eqref{eq:static-rounding}. For movement, we bound the expected Kendall distance between $Q_\rho(H)$ and $Q_\rho(H')$ when $H$ and $H'$ differ in a single arc. Reversing that arc moves one endpoint across the pivot at the other endpoint, and the effect of this move on the remaining vertices is that of deleting a vertex. We therefore first bound the effect of a deletion. Robust sorting also studies perturbations at vertices, using Ulam distance to a target order~\cite[Definition~1 and Theorem~2]{JKY25}.

Throughout this section, $\rho$ is uniform, $Q$ abbreviates $Q_\rho$, and a tournament on a subset of $V$ is rounded with the restriction of $\rho$ to that subset. The following count extends Lemma~\ref{lem:rank} from one vertex to a set. Recall that $e(X,Y)$ counts the arcs from $X$ to $Y$.

\begin{lemma}[Expected cross pairs]\label{lem:cross}
Let $S=A\cup B$ be a partition. The expected number of pairs $(b,a)\in B\times A$ such that $b$ precedes $a$ in $Q(H[S])$ is $e(B,A)$.
\end{lemma}

\begin{proof}
By Lemma~\ref{lem:rank}, a vertex $b\in B$ has expected rank $1+d_S^-(b)$, so its expected number of successors in $Q(H[S])$ is $|S|-1-d_S^-(b)=d_S^+(b)$. Summed over $B$, the expected total number of successors of vertices of $B$ is $e(B,A)+\binom{|B|}2$. Each pair within $B$ contributes exactly one to this total, and each pair $(b,a)\in B\times A$ contributes one exactly when $b$ precedes $a$.
\end{proof}

For $B=\{b\}$ the count is the expected number of vertices after $b$, and for $A=\{a\}$ it is the expected number of vertices before $a$. We call these two special cases \emph{rank counts}.

\paragraph{The deletion function.} For a tournament $H$ and a vertex $v$ of $H$, let $\del(H,v)$ be the expected Kendall distance between $Q(H)$ restricted to the other vertices and $Q(H-v)$. For $x\ge1$, define
\begin{equation}\label{eq:f}
f(x)=\begin{cases}1+(x-1)/(e-1),&1\le x\le e,\\ 1+f(\ln x),&x>e.\end{cases}
\end{equation}
Here $e$ is the base of the natural logarithm. The number of natural logarithms taken before the affine branch is reached is at most $\log^*x$, by comparison with the binary logarithm. In particular $f(x)=O(1+\log^*x)$.

\begin{lemma}[Scalar estimates for deletion]\label{lem:scalar}
The function $f$ is increasing and concave on $[1,\infty)$, with $1\le f(x)\le x$. Define $\Lambda(m,k)=kf(m/k)$ for $0<k\le m$ and $\Lambda(m,0)=0$. Then $\Lambda$ is nondecreasing in each argument and satisfies
\[
\sum_i\Lambda(m_i,k_i)\le\Lambda\Bigl(\sum_im_i,\sum_ik_i\Bigr).
\]
For $x\ge16$ and $0\le y<1$,
\begin{equation}\label{eq:scalar}
(1-y)\,f\!\left(\frac{2x}{3(1-y)}\right)+y\,f(1/y)\le f(x)-\frac y{10}.
\end{equation}
The term $yf(1/y)$ is interpreted as zero at $y=0$.
\end{lemma}

\begin{proof}
Let $a=1/(e-1)<1$, let $e_0=1$ and $e_{j+1}=\exp(e_j)$, and write $\ln^{(j)}$ for the $j$-fold iterated natural logarithm. Unwinding~\eqref{eq:f}, for $j\ge0$ and $x\in[e_j,e_{j+1}]$,
\[
f(x)=j+1+a\bigl(\ln^{(j)}x-1\bigr).
\]
Consecutive formulas agree at $e_j$, where both give $j+1$, so $f$ is continuous. On the $j$th piece the derivative $a\prod_{i=0}^{j-1}1/\ln^{(i)}x$ is positive and decreasing. At a join $e_j$ with $j\ge1$, the right derivative is the left derivative divided by $\ln^{(j-1)}e_j=e$. Thus $f$ is increasing and concave on $[1,\infty)$. Every factor $1/\ln^{(i)}x$ is at most one, so both one-sided derivatives satisfy $f'_\pm(x)\le a$. For $x\ge e$ we also have $f'_\pm(x)=f'_\pm(\ln x)/x\le a/x$. Since $f(1)=1$ and $a<1$, we get $1\le f(x)\le x$.

The function $\Lambda$ is nondecreasing in $m$ because $f$ is increasing. For fixed $m$, the one-sided derivatives of $k\mapsto kf(m/k)$ are of the form $f(x)-xf'_\pm(x)$ with $x=m/k$. For $x\le e$ this is at least $1+a(x-1)-ax=1-a>0$. For $x>e$ it is at least $f(x)-a\ge2-a>0$. Hence $\Lambda$ is nondecreasing in $k$. Integrating the slope bound gives $f(x)\le2+a\ln(x/e)$ for $x\ge e$, so $\Lambda(m,k)\to0$ as $k\to0$, and $\Lambda$ is continuous at $k=0$. For the sum inequality, let $k=\sum_ik_i>0$; otherwise both sides vanish. Concavity of $f$ with the weights $k_i/k$ over the indices with $k_i>0$ gives $\sum_ik_if(m_i/k_i)\le kf\bigl(\sum_{k_i>0}m_i/k\bigr)$. Monotonicity in $m$ then includes the sizes with $k_i=0$.

To prove~\eqref{eq:scalar}, let $x\ge16$ and $0<y<1$; the case $y=0$ follows by continuity since $yf(1/y)\to0$. Put $u=\ln x\ge\ln16>e$ and $\beta=xf'_+(x)=f'_+(u)$. A supporting line of $f$ at $x$ bounds the first term on the left of~\eqref{eq:scalar}:
\[
(1-y)f\!\left(\frac{2x}{3(1-y)}\right)\le(1-y)\Bigl(f(x)+f'_+(x)\Bigl(\frac{2x}{3(1-y)}-x\Bigr)\Bigr)=(1-y)f(x)+\beta\Bigl(y-\frac13\Bigr).
\]
For the second term we claim that $f(z)-\beta z/3\le f(3u)$ for every $z\ge1$. This follows from monotonicity when $z\le3u$. For $z>3u$, since $\ln(3u)>\ln u>1$, concavity gives
\[
f'_+(3u)=\frac{f'_+(\ln(3u))}{3u}\le\frac{f'_+(\ln u)}{3u}=\frac{f'_+(u)}3=\frac\beta3,
\]
so $z\mapsto f(z)-\beta z/3$ is nonincreasing from $3u$ onward. Applying the claim with $z=1/y$, the right side of~\eqref{eq:scalar} minus its left side, divided by $y$, is at least
\[
\begin{aligned}
\frac{f(x)-y/10-(1-y)f(x)-\beta(y-1/3)-yf(1/y)}{y}&\ge f(x)-\beta-f(3u)-\frac1{10}\\
&=1-\beta-\bigl(f(3u)-f(u)\bigr)-\frac1{10},
\end{aligned}
\]
where we used $f(x)=1+f(u)$. Here $\beta\le a/u<a/e$, and integrating the slope bound $f'_\pm(t)\le a/t$ over $[u,3u]$ gives $f(3u)-f(u)\le a\ln3$. The expression is therefore at least $1-a(\ln3+1/e)-1/10>0$, since $a(\ln3+1/e)<0.86$.
\end{proof}

For a tournament $H$ on $m$ vertices and a vertex $v$, let $k$ be the smaller of the indegree and outdegree of $v$. Define the certificate
\[
\kappa(H,v)=\begin{cases}0,&k=0,\\ \min\{2m,\ 32kf(m/k)\},&k>0.\end{cases}
\]
Since $\Lambda$ is nondecreasing in its second argument, $\kappa(H,v)\le32\Lambda(m,k')$ for every $k'$ with $k\le k'\le m$.

\begin{lemma}[Vertex deletion]\label{lem:deletion}
For every tournament $H$ and vertex $v$, $\del(H,v)\le\kappa(H,v)$. That is, $\del(H,v)=0$ if $k=0$, and $\del(H,v)\le\min\{2m,32kf(m/k)\}$ if $k>0$.
\end{lemma}

\begin{proof}
The pivot of a recursive set in $H$ is its earliest label in $\rho$. As long as this label is not $v$, it is also the pivot of the corresponding set in $H-v$, and it splits the vertices other than $v$ in the same way.

\emph{Extreme vertices.} Let $k=0$, so $v$ is a source or a sink, say a source. A source remains a source in every subtournament containing it. Follow the two recursions together. While the pivot is not $v$, they make the same split and $v$ stays in one child. When $v$ becomes the pivot of a set $S$, all other vertices of $S$ form one child, which is $H[S\setminus\{v\}]$ with the same priorities. Hence the two orders agree on the vertices other than $v$, and $\del(H,v)=0$.

\emph{Normalization.} Now let $k>0$. Reversing every arc reverses $Q(H)$ and $Q(H-v)$ for every $\rho$, since it exchanges $L_p$ and $R_p$ at every pivot. It preserves Kendall distance, $k$, and $\kappa$. We may therefore assume that $v$ beats the smaller side: $v\to b$ for every $b$ in a set $B$ of size $k$, and $a\to v$ for every $a$ in the set $A$ of the remaining vertices, where $k\le|A|$. Put $c=e(B,A)$ and $J=c+\binom k2$.

\emph{First pivot $w\ne v$.} Let $H_w$ be the child of $w$ that contains $v$. It is induced by $R_w$ if $w\in A$, and by $L_w$ if $w\in B$. The two outputs place the other child and $w$ identically, so they differ only in the orders of $H_w$ and $H_w-v$, which occupy the same positions. Conditional on $w$ being first, the relative priorities in $H_w$ are uniform. The conditional expected distance is therefore $\del(H_w,v)$.

\emph{First pivot $v$.} The restricted output of $H$ is $Q(H[A])$ followed by $Q(H[B])$. We compare it with $Q(H-v)$ in three groups of pairs. A pair $(b,a)\in B\times A$ is discordant exactly when $b$ precedes $a$ in $Q(H-v)$, and by Lemma~\ref{lem:cross} the expected number of such pairs is $c$. The pairs within $B$ contribute at most $\binom k2$. For the pairs within $A$, remove the vertices of $B$ from $H-v$ one at a time in reference order, and write $H(b)$ for the tournament just before $b$ is removed. The first such tournament is $H-v$ and the last removal leaves $H[A]$. By the triangle inequality for Kendall distance on orders restricted to $A$, and because restriction to $A$ only drops discordant pairs, the discrepancy within $A$ is at most the sum over $b\in B$ of the Kendall distances between $Q(H(b))$ restricted to the other vertices and $Q(H(b)-b)$. Conditional on $v$ being first, the priorities of the other vertices are uniform, so these terms have expectations $\del(H(b),b)$. Alternatively, the distance is at most $\binom{m-1}2$. Averaging over the uniform first pivot,
\begin{equation}\label{eq:deletion-recursion}
m\,\del(H,v)\le\sum_{w\ne v}\del(H_w,v)+\min\Bigl\{\binom{m-1}2,\ J+\sum_{b\in B}\del(H(b),b)\Bigr\}.
\end{equation}

\emph{Counts.} Write $m_w$ for the number of vertices of $H_w$ and $k_w=|B\cap V(H_w)|$. The outdegree of $v$ in $H_w$ is $k_w$, so its smaller degree there is at most $k_w$. Write $m(b)$ for the number of vertices of $H(b)$, and $d_b$ for the smaller degree of $b$ in $H(b)$. Then
\begin{equation}\label{eq:deletion-counts}
\sum_{w\ne v}k_w=mk-2k-J,\qquad\sum_{w\ne v}m_w=\binom m2+|A|k-2c,\qquad\sum_{b\in B}d_b\le J,\qquad\sum_{b\in B}m(b)\le mk.
\end{equation}
For the first count, a pivot $w\in A$ keeps the vertices $b\in B$ with $w\to b$, and a pivot $w\in B$ keeps the vertices $b\in B$ with $b\to w$. The sum is $(|A|k-c)+\binom k2$, which equals $mk-2k-J$ because $m=|A|+k+1$. For the second count, $m_w$ is the outdegree of $w$ in $H$ if $w\in A$ and its indegree if $w\in B$. Summing these degrees counts every arc within $A$ or within $B$ once, every arc from $A$ to $B$ twice, every arc from $B$ to $A$ never, and each of the $m-1$ arcs at $v$ once. This gives $\binom{|A|}2+\binom k2+2(|A|k-c)+m-1$, which equals the stated expression. For the third count, $d_b$ is at most the outdegree of $b$ in $H(b)$, which counts the arcs from $b$ to $A$ and to the vertices of $B$ removed after $b$. Summed over $B$, every arc from $B$ to $A$ and every arc within $B$ is counted at most once. The fourth count holds because each of the $k$ tournaments $H(b)$ has fewer than $m$ vertices.

\emph{Certificate inequality.} We show that
\begin{equation}\label{eq:deletion-certificate}
\sum_{w\ne v}\kappa(H_w,v)+\min\Bigl\{\binom{m-1}2,\ J+\sum_{b\in B}\kappa(H(b),b)\Bigr\}\le m\,\kappa(H,v).
\end{equation}
For a coarse estimate, use $\kappa(H_w,v)\le2m_w$ and bound the minimum by its first argument. Since $k\le|A|$ and $k+|A|<m$, we have $|A|k\le m^2/4$, so the second count in~\eqref{eq:deletion-counts} is at most $3m^2/4$. The left side of~\eqref{eq:deletion-certificate} is then at most $3m^2/2+\binom{m-1}2\le2m^2$. If $m<16k$, then $32kf(m/k)\ge32k>2m$, so $\kappa(H,v)=2m$ and~\eqref{eq:deletion-certificate} holds.

For a refined estimate, let $m\ge16k$, and put $x=m/k\ge16$ and $y=J/(mk)$. Here $0\le y<1$, because $J\le|A|k+\binom k2<mk$. A certificate $\kappa(H',z)$ is at most $32\Lambda(m',k')$, where $m'$ is the number of vertices of $H'$ and $k'\le m'$ is any upper bound on the smaller degree of $z$. By Lemma~\ref{lem:scalar} and the counts~\eqref{eq:deletion-counts},
\[
\sum_{w\ne v}\kappa(H_w,v)\le32\sum_{w\ne v}\Lambda(m_w,k_w)\le32\Lambda\Bigl(\frac{2m^2}3,\ mk-J\Bigr),\qquad\sum_{b\in B}\kappa(H(b),b)\le32\Lambda(mk,J),
\]
where the size budget uses $\binom m2+|A|k\le m^2/2+mk\le m^2/2+m^2/16\le2m^2/3$. Bound the minimum in~\eqref{eq:deletion-certificate} by its second argument and divide by $32mk$. Since $\Lambda(2m^2/3,mk(1-y))/(mk)=(1-y)f\bigl(2x/(3(1-y))\bigr)$ and $\Lambda(mk,mky)/(mk)=yf(1/y)$, inequality~\eqref{eq:scalar} bounds the result by
\[
(1-y)f\!\left(\frac{2x}{3(1-y)}\right)+yf(1/y)+\frac y{32}\le f(x)-\frac y{10}+\frac y{32}\le f(x).
\]
Thus the left side of~\eqref{eq:deletion-certificate} is at most $32mkf(m/k)$. Together with the coarse estimate, it is at most $m\min\{2m,32kf(m/k)\}=m\,\kappa(H,v)$.

\emph{Induction.} We prove $\del(H,v)\le\kappa(H,v)$ by induction on $m$. For $m\le2$ we have $k=0$. For larger $m$ with $k>0$, every $H_w$ and every $H(b)$ has fewer than $m$ vertices, so the induction hypothesis bounds each term on the right of~\eqref{eq:deletion-recursion} by the corresponding certificate. Then~\eqref{eq:deletion-certificate} gives $m\,\del(H,v)\le m\,\kappa(H,v)$.
\end{proof}

\begin{lemma}[One-arc-flip stability]\label{lem:flip}
If tournaments $H$ and $H'$ on $m\ge2$ vertices differ in exactly one arc, then for a shared uniform priority order $\rho$,
\[
\E\,K\bigl(Q_\rho(H),Q_\rho(H')\bigr)\le68f(m).
\]
\end{lemma}

\begin{proof}
Let $uv$ be the reversed arc, with $u\to v$ in $H$ and $v\to u$ in $H'$. All other arcs agree. Hence the common predecessors $A$, the common successors $B$, and the separator sets $C=\{z:u\to z\to v\}$ and $D=\{z:v\to z\to u\}$ of Lemma~\ref{lem:distance} are the same in $H$ and $H'$. Write $s=|C|+|D|$. Induct on $m$. For $m=2$ the distance is one. Let $p$ be the first pivot, which is the same for $H$ and $H'$.

\emph{Separator pivots.} If $p\in C$, then $u\in L_p$ and $v\in R_p$ in both tournaments, and symmetrically if $p\in D$. The splits agree, and neither child contains both endpoints. The children therefore induce the same tournaments in $H$ and $H'$, and the two outputs coincide.

\emph{Common pivots.} If $p\in A\cup B$, the splits agree and both endpoints lie in the same child. The outputs differ only inside that child, which induces a one-arc-flip instance on fewer vertices. By induction and monotonicity of $f$, the conditional expected distance is at most $68f(m)$.

\emph{Endpoint pivots.} Let $p=u$, and let $L$ and $R$ be the children of $u$ in $H$, so that $v\in R$. In $H'$ the children are $L'=L\cup\{v\}$ and $R'=R\setminus\{v\}$, and the arcs inside them agree with $H$. Thus $H'[L']-v=H[L]$ and $H[R]-v=H'[R']$. The two outputs are $Q(H[L])\,u\,Q(H[R])$ and $Q(H'[L'])\,u\,Q(H'[R'])$, and we classify their discordant pairs.
\begin{itemize}[nosep]
\item The pair $\{u,v\}$ is discordant. A pair $\{u,z\}$ with $z\ne v$ is not, since $z$ lies on the same side of the pivot $u$ in both tournaments.
\item A pair $\{v,z\}$ with $z\in R$ is discordant exactly when $z$ precedes $v$ in $Q(H[R])$. This rank count has expectation equal to the indegree of $v$ in $H[R]$, which counts the vertices $z$ with $u\to z\to v$, that is, $|C|$.
\item A pair $\{v,z\}$ with $z\in L$ is discordant exactly when $z$ follows $v$ in $Q(H'[L'])$. This rank count has expectation equal to the outdegree of $v$ in $H'[L']$, which counts the vertices $z$ with $v\to z\to u$, that is, $|D|$.
\item The pairs within $L$ compare $Q(H'[L']-v)$ with $Q(H'[L'])$ restricted to $L$, a deletion of $v$ from $H'[L']$. The pairs within $R'$ similarly correspond to the deletion of $v$ from $H[R]$.
\item A pair with one vertex in $L$ and the other in $R'$ has the same order in both outputs.
\end{itemize}
Conditional on $p=u$, the relative priorities in each child are uniform. The conditional expected distance is therefore exactly $1+s+\del(H[R],v)+\del(H'[L'],v)$. The smaller degree of $v$ in $H[R]$ is at most $|C|$, and in $H'[L']$ it is at most $|D|$. Each child has at most $m$ vertices, so Lemma~\ref{lem:deletion}, the bound $\kappa\le32\Lambda$, and monotonicity of $f$ give
\[
\del(H[R],v)\le\kappa(H[R],v)\le32|C|f(m),\qquad\del(H'[L'],v)\le\kappa(H'[L'],v)\le32|D|f(m).
\]
The conditional bound at $u$ is thus at most $1+s+32sf(m)$. The pivot $v$ is symmetric, with $u$ as the moving vertex: in $H$ it lies in the left child of $v$, in $H'$ in the right child, and its two rank counts are again $|C|$ and $|D|$.

\emph{Averaging.} Let $m_p$ be the size of the child containing both endpoints for $p\in A\cup B$, and let $X_u,X_v$ denote the conditional bounds $1+s+\kappa+\kappa$ just obtained at the endpoint pivots. Since $f(m)\ge1$,
\begin{equation}\label{eq:flip-certificate}
\sum_{p\in A\cup B}68f(m_p)+X_u+X_v\le(m-s-2)\,68f(m)+2+2s+64sf(m)\le68mf(m).
\end{equation}
Dividing by $m$ proves the lemma.
\end{proof}

For arbitrary tournaments $H,H'$ on $V$, reverse their disagreeing arcs one at a time in reference order, using $\rho$ for all intermediate tournaments. The triangle inequality and Lemma~\ref{lem:flip} give
\begin{equation}\label{eq:flip-path}
\E\,K\bigl(Q_\rho(H),Q_\rho(H')\bigr)\le68f(n)\,\Delta(H,H').
\end{equation}
Summing~\eqref{eq:static-rounding} over the snapshots of a block and~\eqref{eq:flip-path} over its transitions bounds the expected Kendall cost of the rounded block trajectory $\boldsymbol\pi=(Q_\rho(H_1),\dots,Q_\rho(H_\ell))$. With a charged start, the first transition is from $\pi_0=Q_\rho(H_0)$. For every fixed tournament trajectory,
\begin{equation}\label{eq:block-rounding}
\E_\rho\bigl[\cL_{K,\beta}(\boldsymbol\pi)\bigr]\le\sum_{t=1}^\ell\Phi_{G_t}(H_t)+68f(n)\,\gamma\sum_{t\in\cI}\Delta(H_{t-1},H_t)\le68f(n)\,\cC(H_1,\dots,H_\ell).
\end{equation}

\begin{proof}[Randomized algorithm for Theorem~\ref{thm:dynamic}]
Section~\ref{sec:compression} handles $n\le2$ and $W=0$, so assume $n\ge3$ and $W>0$. For each block $\beta$, compute a random tournament trajectory with~\eqref{eq:trajectory-approx}, round it with a fresh shared priority order, and let $\boldsymbol\pi^\beta$ be the result. Taking expectation in~\eqref{eq:block-rounding} over the signed solver gives $\E[\cL_{K,\beta}(\boldsymbol\pi^\beta)]\le68\alpha f(n)\OPT_{K,\beta}$. Let $S$ and $M$ be the service cost and priced movement of an optimal original Kendall trajectory, so $S+M=\OPT_K$. By Lemma~\ref{lem:compression}, the expanded trajectory $\hat{\boldsymbol\pi}$ satisfies
\[
\E\bigl[\cL_K(\hat{\boldsymbol\pi})\bigr]\le68\alpha f(n)\sum_\beta\OPT_{K,\beta}+W\le68\alpha f(n)(S+3M)+S\le\bigl(204\alpha f(n)+1\bigr)\OPT_K.
\]
Since $\alpha=O(\sqrt{\log n})$ and $f(n)=O(1+\log^*n)$, this is $O(\sqrt{\log n}\,\log^*n)\OPT_K$. The bound $W\le S$ on the join cost holds for every outcome of the rounding. The number of original snapshots affects only the number of blocks and the output length, while the factor uses $q\le n^4$ per block.

For footrule, use the same trajectory. Termwise application of~\eqref{eq:dg}, including the move from $\pi_0$ when charged, gives $\cL_F(\hat{\boldsymbol\pi})\le2\cL_K(\hat{\boldsymbol\pi})$ for every outcome, and $\OPT_K\le\OPT_F$. This gives the expected factor for either distance. The signed solver and rounding take polynomial expected time per block, there are at most $T$ blocks, and the expansion writes $T$ explicit permutations.
\end{proof}

\paragraph{AI Use Statement.} This work resulted from extensive interaction between the authors and OpenAI's GPT models, primarily GPT-6.2 Astra, with the authors providing suggestions and critically checking the models' responses through iterative exchanges. GPT-6.2 Astra and Claude Opus~5.5 were also used in writing and revising the manuscript through detailed prompts from the authors. The authors directed the process, evaluated the proposed ideas and arguments, and take full responsibility for the content of the paper.

\appendix

\section{Deterministic rounding and MinLA algorithms}\label{app:derand}

Both rounding procedures fix the priorities one decision at a time and use the bounds of Section~\ref{sec:static} and Section~\ref{sec:shared} as pessimistic estimators. In the static case the decisions are the pivots of the recursive sets. In the dynamic case a single priority order serves all tournaments of a block, and the decisions are its labels.

\subsection{Static tournament rounding}\label{app:static-rounding}

\begin{proof}[Deterministic guarantee in Theorem~\ref{thm:tournament}]
Maintain an ordered list of blocks that partition $V$, initially just $V$. To split a block $S$ at a pivot $p\in S$, replace it by $L_p,\{p\},R_p$ in this order, omitting empty parts. A \emph{uniform completion} orders every block by QuickSort with independent uniform priorities and concatenates the blocks in list order. For each block $S$, write $o(S)$ for the number of vertices in earlier blocks. By Lemma~\ref{lem:rank}, the expected absolute position of $u\in S$ after uniform completion is $\mu(u)=o(S)+1+d_S^-(u)$.

\emph{Potential.} Score an edge $\{u,v\}$ inside a block $S$ by $h_{H[S]}(u,v)$, and an edge joining different blocks by $|\mu(u)-\mu(v)|$. The latter is its exact expected length under uniform completion, since the order of its endpoints is fixed. The potential is the weighted sum of these scores. Initially the only block is $V$, so the potential is $\Phi_G(H)$. When all blocks are singletons, $\mu(u)$ is the position of $u$, and the potential is $L_G(\pi)$ for the resulting arrangement $\pi$.

\emph{One split.} Fix a nonsingleton block $S$, and compare the current potential with the average, over $p\in S$, of the potential after splitting $S$ at $p$. Edges inside other blocks keep their scores. Consider an edge joining different blocks. Its endpoints remain in blocks whose relative order is fixed, so the sign of the difference of their $\mu$-values does not depend on $p$. For $z\in S$, the new value $\mu_p(z)$ is the expected absolute position of $z$ under uniform completion conditional on $p$ being the first pivot of $S$, and the law of total expectation shows that its average over $p\in S$ is $\mu(z)$. The $\mu$-values outside $S$ do not change. Hence the average new score of this edge equals its current score. Now consider an edge $\{u,v\}$ inside $S$, in the notation of Lemma~\ref{lem:distance}. If $p\in A\cup B$, the endpoints stay together in $S_p$, and the new score is $h_{H[S_p]}(u,v)$. If $p\in K\cup\{u,v\}$, the endpoints land in different blocks, and the new score $|\mu_p(u)-\mu_p(v)|$ is the conditional expected distance $\E[\Delta\mid P=p]$. The average new score is therefore the middle expression in~\eqref{eq:distance-average}, which is at most the current score $h_{H[S]}(u,v)$. Since the weights are nonnegative, the average new potential is at most the current potential, and some pivot does not increase it.

\emph{Algorithm.} At each step split the leftmost nonsingleton block using the pivot with minimum new potential, breaking ties by $\prec$. After at most $n-1$ splits all blocks are singletons, and the final arrangement satisfies $L_G(\pi)\le\Phi_G(H)$. Each split has at most $n$ candidate pivots. Offsets, degrees, and separator counts can be computed in $O(n^2+n|E|)$ arithmetic operations per candidate. All scores are integers. Clearing denominators of the weights multiplies all potentials by the same positive factor and makes their comparisons integer operations of polynomial bit length.
\end{proof}

\begin{proof}[Deterministic algorithm for Theorem~\ref{thm:static}]
For $n\le2$, return any arrangement. Otherwise apply Lemma~\ref{lem:signed-det} in Appendix~\ref{app:signed} to the instance~\eqref{eq:service-constraint}. The nonnegative baseline in~\eqref{eq:baseline} and the equality in Theorem~\ref{thm:tournament} give $\Phi_G(H)\le O(\sqrt{\log n})\OPT(G)$ for the resulting tournament. The deterministic rounding above yields an arrangement of cost at most $\Phi_G(H)$ in polynomial time.
\end{proof}

\subsection{Shared-priority rounding for offline MinLA}\label{app:shared-rounding}

Fix a block, a tournament trajectory $H_1,\dots,H_\ell$, and, in the charged case, $H_0=H_{\pi_0}$. For each $t\in\cI$, fix the sequence of tournaments from $H_{t-1}$ to $H_t$ that reverses their disagreeing arcs one at a time in reference order, as in~\eqref{eq:flip-path}. Let $\Psi_0$ denote the middle expression in~\eqref{eq:block-rounding}. We construct a priority order $\rho$ such that the rounded trajectory $\pi_t=Q_\rho(H_t)$ satisfies
\begin{equation}\label{eq:det-block}
\cL_{K,\beta}(\boldsymbol\pi)\le70\,\Psi_0\le70\cdot68f(n)\,\cC(H_1,\dots,H_\ell).
\end{equation}
The labels of $\rho$ are fixed one at a time, from the earliest to the latest. The analysis keeps a collection of \emph{tasks}. A task describes a cost incurred inside one recursive call of QuickSort, as a function of the priorities not yet fixed, together with a certificate that bounds this cost on average. Fixing the next label exposes it as the pivot of every task in which it appears.

\paragraph{Tasks and potential.} Suppose the labels $p_1,\dots,p_j$ are fixed, and let $R$ be the set of the remaining labels. A task $\tau$ consists of a live set $S_\tau\subseteq R$, one or two tournaments on $S_\tau$, a weight $w_\tau>0$, a certificate $\kappa_\tau\ge0$, and a realized cost $c_\tau(\sigma)\ge0$ for each order $\sigma$ of $R$. The realized cost is computed from QuickSort on $S_\tau$ with the priorities of $\sigma$, so it depends only on the restriction of $\sigma$ to $S_\tau$. A state is a collection of tasks together with an accumulated charge $\Gamma\ge0$. Its potential is
\[
\Psi=\Gamma+\sum_\tau w_\tau\kappa_\tau.
\]
We maintain the following invariant. For every order $\sigma$ of $R$, the block cost $\cL_{K,\beta}(\boldsymbol\pi)$ for $\rho=(p_1,\dots,p_j,\sigma)$ is at most $\Gamma+\sum_\tau w_\tau c_\tau(\sigma)$.

\paragraph{Exposure.} When a label $p\in R$ is fixed next, every task $\tau$ with $p\in S_\tau$ is replaced by successor tasks of the same weight, with live sets contained in $S_\tau\setminus\{p\}$, and $w_\tau\chi_\tau(p)$ is added to $\Gamma$ for a charge $\chi_\tau(p)\ge0$. Tasks with $p\notin S_\tau$ are kept unchanged. Every earlier label lies outside $S_\tau$, so $p$ is the first pivot of $S_\tau$. For each type of task below we verify two conditions.
\begin{enumerate}[label=(E\arabic*),nosep]
\item\label{it:dominate} \emph{Domination.} For every order $\sigma$ of $R\setminus\{p\}$, $c_\tau(p,\sigma)\le\chi_\tau(p)+\sum_{\tau'}c_{\tau'}(\sigma)$, where $\tau'$ ranges over the successors of $\tau$ at $p$.
\item\label{it:average} \emph{Average.} $\frac1{|S_\tau|}\sum_{p\in S_\tau}\bigl(\chi_\tau(p)+\sum_{\tau'}\kappa_{\tau'}\bigr)\le\kappa_\tau$.
\end{enumerate}
Condition~\ref{it:dominate} preserves the invariant. Let $p$ be uniform on $R$. Conditional on $p\in S_\tau$, the label $p$ is uniform on $S_\tau$, and otherwise $\tau$ is unchanged. Hence condition~\ref{it:average} and linearity show that the expected potential after fixing $p$ is at most $\Psi$, even when live sets overlap. Some label therefore does not increase the potential.

\paragraph{Types of tasks.} Below, $S$ is the live set of the task, $m=|S|$, and $Q$ denotes QuickSort with the priorities of $\sigma$. Each condition reuses an estimate from Section~\ref{sec:static} or Section~\ref{sec:shared}, with the inductive bounds replaced by the certificates of the successors.

\emph{Counting tasks.} A counting task has a tournament $H$ on $S$ and a partition $S=A\cup B$. Its realized cost is the number of pairs $(b,a)\in B\times A$ with $b$ before $a$ in $Q(H)$, and its certificate is $e(B,A)$. A pivot $p$ fixes the relative order of $p$ with every other vertex, and of every vertex of $L_p$ with every vertex of $R_p$. Charge the number $|B\cap(L_p\cup\{p\})|\cdot|A\cap(R_p\cup\{p\})|$ of fixed pairs with the vertex of $B$ first, and create counting tasks on $H[L_p]$ and $H[R_p]$ with the induced partitions. Condition~\ref{it:dominate} holds with equality. By Lemma~\ref{lem:cross} in the children, the charge plus the successor certificates is the conditional expected cost given the first pivot $p$. By Lemma~\ref{lem:cross} in $S$ and the law of total expectation, its average over $p$ is $e(B,A)$, so condition~\ref{it:average} holds with equality. A \emph{rank count} is a counting task with $|A|=1$ or $|B|=1$.

\emph{Service tasks.} A service task has a tournament $H$ on $S$ and two vertices $u,v\in S$. Its realized cost is the distance between $u$ and $v$ in $Q(H)$, which equals their distance in the final arrangement because every recursive call outputs a contiguous segment. Its certificate is $h_H(u,v)$. Use the notation of Lemma~\ref{lem:distance}. At a pivot $p\in A\cup B$, create a service task on the child $S_p$. At $p\in K$, with $(a,b)$ as in that proof, charge two and create the rank counts of the vertices after $a$ in $Q(H[L_p])$ and of the vertices before $b$ in $Q(H[R_p])$. At $p=u$ with $v\in R_u$, charge one and create the rank count of the vertices before $v$ in $Q(H[R_u])$. With $v\in L_u$, create instead the rank count of the vertices after $v$ in $Q(H[L_u])$. The pivot $p=v$ is symmetric. In every case condition~\ref{it:dominate} holds with equality, by the description of the vertices between the endpoints in the proof of Lemma~\ref{lem:distance}. The charge plus the successor certificates equals $h_{H[S_p]}(u,v)$ for $p\in A\cup B$ and $\E[\Delta\mid P=p]$ otherwise. Condition~\ref{it:average} is therefore the second inequality in~\eqref{eq:distance-average}.

\emph{Deletion tasks.} A deletion task has a tournament $H$ on $S$ and a vertex $v\in S$. Its realized cost is the Kendall distance between $Q(H)$ restricted to $S\setminus\{v\}$ and $Q(H-v)$, and its certificate is $\kappa(H,v)$. Reverse $H$ if necessary, which changes neither the realized cost for any order nor the certificate, so that $v$ beats the smaller side $B$, and use the notation of the proof of Lemma~\ref{lem:deletion}. At a pivot $w\ne v$, create the deletion task $(H_w,v)$. At $v$, there are two options. Either charge $\binom{m-1}2$ and create no successors, or charge $\binom k2$ and create the counting task on $H-v$ with the partition $(A,B)$ and the deletion tasks $(H(b),b)$ for $b\in B$. Choose the option with the smaller sum of charge and successor certificates. Condition~\ref{it:dominate} holds by the decomposition of the discordant pairs in that proof, and condition~\ref{it:average} is~\eqref{eq:deletion-certificate}.

\emph{Flip tasks.} A flip task has two tournaments $H,H'$ on $S$ that differ in one arc $uv$. Its realized cost is $K(Q(H),Q(H'))$, and its certificate is $68f(m)$. Use the notation of the proof of Lemma~\ref{lem:flip}. At a separator pivot, charge zero and create no successors. At a common pivot, create a flip task on the child containing both endpoints. At $u$, charge one and create the rank counts of the vertices before $v$ in $Q(H[R])$ and after $v$ in $Q(H'[L'])$, and the deletion tasks $(H[R],v)$ and $(H'[L'],v)$. The pivot $v$ is symmetric. Condition~\ref{it:dominate} holds by the classification of the discordant pairs in that proof, and condition~\ref{it:average} is~\eqref{eq:flip-certificate}.

\paragraph{Initialization and termination.} Initially $R=V$ and $\Gamma=0$. For each time $t$ and each edge $\{u,v\}$ of $G_t$ with positive weight, create the service task $(H_t,u,v)$ of weight $w_t(\{u,v\})$. For each $t\in\cI$ and each single reversal on the fixed sequence from $H_{t-1}$ to $H_t$, create a flip task of weight $\gamma$ for the two tournaments before and after that reversal. By the triangle inequality, $K(\pi_{t-1},\pi_t)$ is at most the sum of the realized flip costs on the corresponding sequence, and with a charged start this includes the move from $Q_\rho(H_0)=\pi_0$. Hence the invariant holds initially, and the initial potential is $\Psi_0$.

A deletion task with $k=0$ has zero realized cost for every order, by the extreme-vertex case of Lemma~\ref{lem:deletion}. A counting task with certificate zero has a nonnegative integer cost with zero expectation under a uniform order, by Lemma~\ref{lem:cross}, so its cost is zero for every order. Such tasks, and tasks with fewer than two vertices, are dropped without affecting the invariant. Every remaining task has certificate at least one. When all labels are fixed, $R$ is empty and no task remains, so the invariant gives $\cL_{K,\beta}(\boldsymbol\pi)\le\Gamma=\Psi$.

With exact arithmetic, fixing at each step a label of minimum new potential would give $\cL_{K,\beta}(\boldsymbol\pi)\le\Psi_0$. Two issues remain. The number of tasks must stay polynomial, and the certificates involve irrational values of $f$.

\paragraph{Weights and number of live tasks.} Let $b_0$ be the number of initial tasks and $W_0$ the sum of their weights. If $b_0=0$, every priority order suffices. Otherwise set $N=b_0n^2$ and $\lambda=W_0/N$. Give each initial task of weight $w$ the integer weight $\lceil w/\lambda\rceil\le N+1$, and give all its successors the same integer weight. Since $\lambda\lceil w/\lambda\rceil\ge w$, the invariant for the integer weights, multiplied by $\lambda$, still bounds the block cost. Every initial certificate lies in $[1,68n]$, since $h_{H_t}(u,v)\le n-1$ and $f(n)\le n$. Thus $\Psi_0\ge W_0$, and the initial potential with integer weights, multiplied by $\lambda$, is at most $\Psi_0+68nb_0\lambda=\Psi_0+68W_0/n$. With integer weights the initial potential is at most $68nb_0(N+1)$. The precision rule below increases the potential by less than one in total. Since every live task contributes at least one, the number of live tasks then never exceeds $B_0=68nb_0(N+1)+1$. Each task has at most $n+2$ successors at a pivot, so each candidate label produces at most $(n+2)B_0$ tasks.

\paragraph{Precision.} Charges and counting certificates are integers and are computed exactly. Every other certificate is an integer of at most $2n$, or an integer of at most $68n$ times a value of $f$ at a rational number in $[1,n]$. Suppose that each value of $f$ is computed with absolute error at most
\[
\varepsilon=\frac1{10^6(n+1)^5(B_0+1)(N+1)}.
\]
For each candidate label, compute the new potential with these approximations, choosing the option of every exposed deletion task by its approximate values, and fix a label of minimum approximate potential. Each approximate potential involves at most $2(n+2)B_0$ values of $f$, counting both options of the deletion tasks, each with a multiplier of at most $68n(N+1)$. Its error is therefore at most $E_0=136n(n+2)B_0(N+1)\varepsilon<1/(4n)$, uniformly over all candidates and all option choices. Let $p^*$ be a label that does not increase the potential when its deletion options are chosen exactly. Choosing the options by approximate values can only decrease an approximate potential, so the approximate potential of $p^*$ is at most its true potential with exact options plus $E_0$, hence at most $\Psi+E_0$. The chosen label has true new potential at most its approximate potential plus $E_0$, and its approximate potential is at most that of $p^*$. Hence each step increases the potential by at most $2E_0<1/(2n)$, and the total increase over the $n$ steps is below one. This proves the bound on the number of live tasks by induction. The final cost is at most $\lambda$ times the final integer-weight potential, which is at most
\[
\Psi_0+\frac{68W_0}n+\lambda\le\Psi_0+68W_0+W_0\le70\,\Psi_0.
\]
This proves~\eqref{eq:det-block}.

\paragraph{Evaluating $f$.} The arguments of $f$ are rationals in $[1,n]$. To evaluate $f(x)$, compute the iterates $y_0=x$ and $y_{i+1}=\ln y_i$ while $y_i>e$, and return $j+1+(y_j-1)/(e-1)$ at the first iterate $y_j\le e$. There are at most $\log^*n+1$ iterates. To evaluate a logarithm of a rational $z\ge1$, reduce $z$ to $[1,2)$ by powers of two and use
\[
\ln z=2\sum_{j\ge0}\frac1{2j+1}\Bigl(\frac{z-1}{z+1}\Bigr)^{2j+1},
\]
whose ratio is at most $1/3$ in absolute value. The same series at $z=2$ computes $\ln2$, and the series for $e$ gives rational bounds on $e$. Truncate and round every intermediate result to a dyadic rational. The logarithm is $1$-Lipschitz on $[1,\infty)$, and the affine branch has slope $1/(e-1)<1$, so the errors of the levels add without amplification. The comparison $y_i>e$ need not be decided exactly. If $y_i$ is within the error budget of $e$, either branch may be used, because the two candidate values agree at $y_i=e$ and both are Lipschitz with constant at most one there. Using precision $\varepsilon/(4(\log^*n+3))$ at every level yields absolute error at most $\varepsilon$ in polynomial bit time.

\begin{proof}[Deterministic algorithm for Theorem~\ref{thm:dynamic}]
Use the preprocessing in Section~\ref{sec:compression}, including its solutions for zero weight or at most two vertices. Apply Lemma~\ref{lem:signed-det} to each block's signed instance. Adding the nonnegative service baseline in~\eqref{eq:trajectory-baseline} and using~\eqref{eq:trajectory-lower} yields $\cC\le\alpha'\OPT_{K,\beta}$ for the resulting tournament trajectory, with $\alpha'=O(\sqrt{\log n})$. The priority order constructed above gives a block cost of at most $4760\,\alpha'f(n)\OPT_{K,\beta}$ by~\eqref{eq:det-block}. As in the randomized proof, Lemma~\ref{lem:compression} gives an expanded trajectory of Kendall cost at most $4760\,\alpha'f(n)(S+3M)+S=O(\sqrt{\log n}\,\log^*n)\OPT_K$. The footrule comparison in~\eqref{eq:dg} applies to this trajectory with the same start convention. The signed solver and priority selection run in polynomial time per block, there are at most $T$ blocks, and the expansion writes $T$ arrangements.
\end{proof}

\section{Deterministic signed Min UnCut}\label{app:signed}

\begin{lemma}[Deterministic signed approximation]\label{lem:signed-det}
For signed Min UnCut on $q\ge2$ Boolean variables with nonnegative rational weights, a deterministic polynomial-time algorithm returns an assignment with total violated weight at most $O(\sqrt{\log q})$ times the optimum.
\end{lemma}

We use the antipodal relaxation and ball rounding of Agarwal et al.~\cite[Sections~2 and~4]{ACMM05}. Their rounding is randomized only in the search for well-separated sets, which uses Gaussian projections. We replace this search by an enumeration of lattice directions in a space of dimension $O(\log q)$, obtained by deterministic dimension reduction. The structure theorem of Arora, Rao, and Vazirani~\cite{ARV09}, in the matching-cover form of Lee~\cite{Lee05} and Sherman~\cite{She09}, shows that the enumeration succeeds. Section~\ref{app:relaxation} sets up the relaxation and solves it in rational arithmetic, Section~\ref{app:vectors} constructs the low-dimensional vectors, Section~\ref{app:separated} finds separated sets, and Section~\ref{app:balls} rounds and proves Lemma~\ref{lem:signed-det}.

\subsection{Preprocessing and the antipodal relaxation}\label{app:relaxation}

Clear denominators of the weights by multiplying by their product, discard zero-weight constraints, and set aside constraints $x_i\oplus x_i=b$, whose penalty is fixed. These operations and the final restoration of the fixed penalty preserve the approximation factor. Solve instances with at most two variables by enumeration. Propagate parity from one chosen value in each connected component of the constraint graph. If this satisfies the remaining constraints, return the assignment. Otherwise every assignment violates positive integer weight, so the remaining optimum $P^*$ is at least one. We assume this case from now on.

\paragraph{Doubled graph.} For each variable $i$, create two signed indices $i$ and $-i$. A constraint $x_i\oplus x_j=b$ of weight $c$ adds the edges $\{i,j\},\{-i,-j\}$ if $b=0$, or $\{i,-j\},\{-i,j\}$ if $b=1$, each of weight $c$. Parallel edges contribute with multiplicity, and $c_{ij}$ denotes the total weight between $i$ and $j$. An assignment corresponds to the cut that puts $i$ on the positive side if $x_i=1$ and $-i$ on the positive side if $x_i=0$. Thus a cut that assigns opposite sides to antipodes is the same as an assignment. The two copies of a constraint cross this cut exactly when the constraint is violated, so the cut has weight $2P$, where $P$ is the violated weight of the assignment.

\paragraph{Relaxation.} Replace the sides by unit vectors $a_i$ with $a_{-i}=-a_i$, and write $d(i,j)=\|a_i-a_j\|^2$ for signed indices $i,j$. Impose all triangle inequalities $d(i,k)\le d(i,j)+d(j,k)$ on signed indices, and minimize the volume
\begin{equation}\label{eq:volume}
V=\sum_{\{i,j\}}c_{ij}\,d(i,j).
\end{equation}
Each assignment, with $a_i=\pm a$ for a fixed unit vector $a$, is feasible with $d\in\{0,4\}$ and volume $8P$. The vectors are encoded by a $q\times q$ Gram matrix $G$ on the positive indices with unit diagonal. Its signed distances are
\[
d(i,j)=2-2G_{ij},\qquad d(i,-j)=2+2G_{ij}\qquad(i,j>0),
\]
extended by $d(-i,-j)=d(i,j)$. In particular $d$ is symmetric under the antipodal map, and $d(i,-i)=4$. The triangle inequalities and the volume are linear in $G$, and the free coordinates are the entries above the diagonal.

\begin{lemma}[Solving the relaxation]\label{lem:sdp}
In polynomial time one can compute a rational symmetric matrix $G$ with unit diagonal and $G\succeq\lambda I$ for a positive rational $\lambda$, whose signed distances satisfy all triangle inequalities and whose volume is at most $32P^*$.
\end{lemma}

\begin{proof}
Let $M_0=1+\sum_{\{i,j\}}c_{ij}$ over the doubled graph, and put $\lambda_0=1/(1000M_0)$. For a budget $B$, let $\mathcal K_B$ be the set of symmetric matrices with unit diagonal that satisfy the triangle inequalities, the volume bound $V\le16B$, and $G\succeq(\lambda_0/2)I$. Try the budgets $B=1,2,4,\dots$ through the first power of two at least $M_0$, and stop at the first budget for which the procedure below returns a point.

\emph{Separation oracle.} A violated linear inequality is itself a rational separating hyperplane. For the matrix inequality, eliminate positive diagonal pivots of $G-(\lambda_0/2)I$ by Schur complements. A negative diagonal entry of a residual matrix gives a coordinate witness. If a residual matrix $A$ has $A_{ii}=0$ and $A_{ij}\ne0$, then the vector $e_i-A_{ij}e_j/(1+|A_{jj}|)$ has negative quadratic form. A zero residual matrix certifies positive semidefiniteness. Pulling a witness back through the elimination gives a rational vector $x$ with $x^{\mathsf T}(G-(\lambda_0/2)I)x<0$, and the inequality $x^{\mathsf T}(G-(\lambda_0/2)I)x\ge0$ is a linear cut in the free coordinates. Minor formulas bound the bit lengths of the Schur complements and the witness.

\emph{Outer and inner balls.} Unit diagonal and positive semidefiniteness give $|G_{ij}|\le1$, so $\mathcal K_B$ lies in the ball of radius $q+1$ around the origin in the free coordinates. Now let $B\ge P^*$. We show that $\mathcal K_B$ contains the ball of radius $r=\lambda_0/[100(q+1)]$ around
\[
G_0=(1-\lambda_0)ss^{\mathsf T}+\lambda_0I,
\]
where $s\in\{-1,1\}^q$ is an optimal assignment written in signs. The minimum eigenvalue of $G_0$ is at least $\lambda_0$. Each signed distance of $G_0$ differs from that of $s$ by at most $2\lambda_0$, so its volume is at most $8P^*+4M_0\lambda_0$. For three signed indices with distinct underlying variables, $G_0$ has distances $(1-\lambda_0)d_s+2\lambda_0$, where $d_s$ are the distances of $s$, so its triangle inequalities have slack at least $2\lambda_0$. Triangles with a repeated underlying variable hold for every matrix with unit diagonal and entries in $[-1,1]$: they follow from $0\le d\le4$, or from the identity $d(i,j)+d(-i,j)=4$. A perturbation of Euclidean norm at most $r$ in the free coordinates has spectral norm at most $\sqrt2r\le2r$, changes each distance by at most $2r$, every triangle slack by at most $6r$, and the volume by at most $2M_0r$. These changes keep the minimum eigenvalue above $\lambda_0/2$, all triangle slacks positive, and the volume at most $8P^*+1\le16B$.

\emph{Ellipsoid method.} Apply rational ellipsoid feasibility with the outer radius $q+1$, the inner radius $r$, and the exact separation oracle~\cite[Section~2]{GLS81}. It returns a rational point of $\mathcal K_B$, or certifies that $\mathcal K_B$ contains no ball of radius $r$. Both radii and the oracle have polynomial bit complexity, and the number of budgets is polynomial in the input bit length. Since $P^*\le M_0$, the first budget $B$ at least $P^*$ is tried, it is less than $2P^*$, and it must return a point. The first successful budget is therefore below $2P^*$, and its point has volume at most $16B<32P^*$.
\end{proof}

\subsection{Low-dimensional unit vectors}\label{app:vectors}

Engebretsen, Indyk, and O'Donnell~\cite{EIO02} obtain deterministic dimension reduction via conditional expectations. The following fixed-distortion construction gives the rational arithmetic needed here.

\begin{lemma}[Rational dimension reduction]\label{lem:jl}
Given $N\ge1$ nonzero rational vectors in $\mathbb Q^D$, one can deterministically compute a rational linear map $J$ into $k=O(1+\log N)$ dimensions in polynomial bit time such that
\[
\tfrac12\|v\|^2\le\|Jv\|^2\le\tfrac32\|v\|^2
\]
for every vector $v$ in the list. We may take $k\ge2$.
\end{lemma}

\begin{proof}
Choose an even integer $p\ge2+\log(2N)$ of order $1+\log N$, and take $k$ to be a perfect square between $Cp$ and $4Cp$ for a sufficiently large absolute constant $C$. Start with a $k\times D$ matrix of independent random signs divided by $\sqrt k$. For a fixed vector $v$, one unscaled row gives $X=\sum_j\varepsilon_jv_j/\|v\|$. Since $\cosh u\le\exp(u^2/2)$, the moment generating function of $X$ is bounded by that of a standard Gaussian. The resulting tail bound and its integrated moments are
\[
\Pr(|X|\ge t)\le2\exp(-t^2/2),\qquad\E|X|^{2j}\le2^{j+1}j!.
\]
Put $Z=X^2-1$. Then $\E Z=0$ and $\E|Z|^j\le2^{j-1}(\E X^{2j}+1)\le8^jj!$ for $j\ge2$. Summing the exponential series gives $\E\exp(tZ)\le1+64t^2/(1-8|t|)\le\exp(128t^2)$ for $|t|\le1/16$. For the sum $Y$ of $k$ independent copies of $Z$, Chernoff's bound gives $\Pr(|Y|\ge u)\le2\exp(-c\min\{u^2/k,u\})$ with an absolute $c>0$. Integrating $pu^{p-1}$ times this tail yields $\|Y\|_p\le C'(\sqrt{kp}+p)$: the Gaussian and exponential integrals give constant powers times $k^{p/2}(p/2)!$ and $p!$, respectively.

For $v$, the squared norm ratio $\|Jv\|^2/\|v\|^2$ is $1+Y/k$. Choose $C$ large enough that $2\|Y\|_p/k\le1/2$. Then the sum over the list of $\E(2Y/k)^p$ is at most $N2^{-p}<1$. Fix the signs one at a time, choosing a value that does not increase this conditional sum. To do so, compute for each row the moments through order $2p$ of its unnormalized signed linear sum $\sum_j\varepsilon_jv_j$. Add one remaining sign at a time and use the binomial formula to update the moments, treating the fixed signs as a constant. From these moments obtain the moments of $Z$ through order $p$, then combine rows by the same formula for the moments of $Y$. Only powers of the rational squared norm $\|v\|^2$ appear in denominators from normalization, so the comparisons are exact.

The moments have polynomial bit length. For each vector, a common denominator for its coordinates raised to order $2p$, together with the needed powers of $\|v\|^2$ and of $k$, bounds the sizes of the denominators. Numerator sizes are bounded by the maximum possible absolute signed row sum, the polynomial degrees, and the number of rows. Sums over the $N$ vectors still have polynomial bit length. The final sum of nonnegative terms is below one, so every vector has $|Y/k|<1/2$. Since $k$ is a perfect square, the completed map is rational.
\end{proof}

\begin{lemma}[Unit vectors]\label{lem:unit}
From the matrix of Lemma~\ref{lem:sdp}, one can compute in polynomial time rational vectors $z_i\in\mathbb Q^k$ for the signed indices, with $k=O(1+\log q)$, $k\ge2$, and $z_{-i}=-z_i\ne0$, such that $y_i=z_i/\|z_i\|$ satisfies
\begin{equation}\label{eq:unit-distortion}
\|y_i-y_j\|^2\le C_d\,d(i,j)
\end{equation}
for all signed indices $i,j$, where $C_d=13$.
\end{lemma}

\begin{proof}
Factor the positive definite matrix as $G=LDL^{\mathsf T}$ over the rationals, with $L$ unit lower triangular and $D$ positive diagonal. Its entries have polynomial bit length by minor formulas. Approximate each $\sqrt{D_{ll}}$ to relative error $1/100$ by dyadic bisection, and use these numbers in place of the diagonal of $D^{1/2}$ in the factor $LD^{1/2}$. Denote the resulting rational rows by $x_i$ and put $x_{-i}=-x_i$. Termwise comparison of the diagonal quadratic forms gives $0.99^2\|a_i\pm a_j\|^2\le\|x_i\pm x_j\|^2\le1.01^2\|a_i\pm a_j\|^2$ for the vectors $a_i$ with Gram matrix $G$. This holds for all signed pairs, including very short ones, and also gives $0.99^2\le\|x_i\|^2\le1.01^2$.

Apply Lemma~\ref{lem:jl} to the list of the rows $x_i$ for positive $i$ and all nonzero vectors $x_i-x_j$ and $x_i+x_j$. The list has size $O(q^2)$, so $k=O(1+\log q)$. Put $z_i=Jx_i$, so that $z_{-i}=-z_i$ and $z_i-z_j=J(x_i-x_j)$ for all signed indices. Then $\|z_i\|^2\ge0.49$, and $\|z_i-z_j\|^2\le1.5\cdot1.01^2\,d(i,j)$. For nonzero $u,w$ with $\|u\|\le\|w\|$,
\[
\Bigl\|\frac u{\|u\|}-\frac w{\|w\|}\Bigr\|\le\frac{\|u-w\|}{\|u\|}+\|w\|\Bigl(\frac1{\|u\|}-\frac1{\|w\|}\Bigr)\le\frac{2\|u-w\|}{\|u\|}.
\]
Applied to $z_i$ and $z_j$, this gives $\|y_i-y_j\|^2\le4\cdot1.5\cdot1.01^2\,d(i,j)/0.49\le13\,d(i,j)$.
\end{proof}

We use the vectors $y_i$ only for projection tests, and the original distances $d$ for separation, triangle inequalities, and cost.

\subsection{Finding antipodally separated sets}\label{app:separated}

We use the matching-cover form of the chaining argument of Arora, Rao, and Vazirani, due to Lee~\cite{Lee05}, as stated by Sherman~\cite[Definition~2.1 and Theorem~2.2 of the full version]{She09}. For a list of points $v_1,\dots,v_s\in\mathbb R^k$, a $(\sigma,\beta)$-matching cover assigns to each $g\in\mathbb R^k$ a directed matching $M(g)$ on $[s]$, measurably in $g$, with the following three properties. Every edge $(i,j)\in M(g)$ has $(v_j-v_i)\cdot g\ge\sigma$. An edge $(i,j)$ belongs to $M(g)$ exactly when $(j,i)$ belongs to $M(-g)$. For a standard Gaussian vector $g$, $\E|M(g)|\ge\beta s$.

\begin{theorem}[Matching-cover chaining~\cite{ARV09,Lee05,She09}]\label{thm:chaining}
For all $\sigma,\beta>0$ there are constants $c_{\mathrm{ch}}>0$ and $C_{\mathrm{ch}}$ with the following property. Let $v_1,\dots,v_s\in\mathbb R^k$, $s\ge2$, be distinct points with $\|v_i\|\le1$ and $\sum_{i<j}\|v_i-v_j\|^2=s^2$, and let $M$ be a $(\sigma,\beta)$-matching cover for them. Then there are directions $g_1,\dots,g_R$ with $R\le C_{\mathrm{ch}}\sqrt{\log s}$ and indices $i_0,\dots,i_R$ with $(i_{r-1},i_r)\in M(g_r)$ for every $r$ and $\|v_{i_0}-v_{i_R}\|^2\ge c_{\mathrm{ch}}$.
\end{theorem}

A list of \emph{entries} consists of copies of signed indices, together with a fixed-point-free involution $j\mapsto\bar j$ on the entries such that $\bar j$ is a copy of the antipode of the index of $j$. Each entry inherits the vector $y$ and the distances $d$ of its index, so $y_{\bar j}=-y_j$, the triangle inequalities hold on entries, and $d(i,\bar i)=4$.

\begin{lemma}[Deterministic antipodal separation]\label{lem:separation}
Let $y_i$ be the vectors of Lemma~\ref{lem:unit}, and let a list of $s\ge2$ entries be given. In time polynomial in $q$ and $s$, one can find a set $\mathcal P$ of at least $s/16$ entries with $d(i,\bar j)\ge\delta$ for all $i,j\in\mathcal P$, where $\delta$ is a dyadic number with $\delta\ge c_0/\sqrt{\log s}$ for an absolute constant $c_0>0$.
\end{lemma}

\begin{proof}
Set $\zeta=1/8$ and $\theta=1/1024$.

\emph{The search.} For each scale $\delta=1,1/2,1/4,\dots$ in order, enumerate the directions $w\in\theta\mathbb Z^k$ with $\|w\|\le11\sqrt k$. The candidates for $w$ are the entries $i$ with $y_i\cdot w\ge\zeta$. Join two distinct candidates $i,j$ if $d(i,\bar j)<\delta$. This relation is symmetric, because the antipodal symmetry of $d$ gives $d(i,\bar j)=d(\bar i,j)=d(j,\bar i)$. Remove the endpoints of a maximal matching in this graph. Any two distinct unmatched candidates $i,j$ satisfy $d(i,\bar j)\ge\delta$, and every entry satisfies $d(i,\bar i)=4$. Return the unmatched candidates as soon as they number at least $s/16$.

\emph{Enumeration.} With $C_0=(11/\theta)^2$, the directions are $\theta u$ for the integer vectors $u$ with $\|u\|^2\le C_0k$. Their number is at most
\[
e^k\sum_{u\in\mathbb Z^k}\exp(-\|u\|^2/C_0)=\Bigl(e\sum_{j\in\mathbb Z}\exp(-j^2/C_0)\Bigr)^k,
\]
which is polynomial in $q$ for $k=O(1+\log q)$. Generate the coordinates successively within the remaining squared budget. Every valid prefix extends by zeros, so the enumeration takes time polynomial in its output. To test $y_i\cdot w\ge\zeta$, check that $z_i\cdot w$ is positive and that $(z_i\cdot w)^2\ge\zeta^2\|z_i\|^2$. These tests use rational arithmetic.

It remains to show that the search succeeds at every scale $\delta<c_{\mathrm{ch}}/(2C_dC_{\mathrm{ch}}\sqrt{\log s})$, for the constants of Theorem~\ref{thm:chaining} with $\sigma=\zeta/2$ and $\beta=1/150$. Then it stops after $O(1+\log\log s)$ scales at a dyadic $\delta\ge c_{\mathrm{ch}}/(4C_dC_{\mathrm{ch}}\sqrt{\log s})$. So suppose that every direction fails at a scale $\delta$.

\emph{Good directions.} Call a standard Gaussian vector $g$ good if $\|g\|\le10\sqrt k$ and at least $s/5$ entries satisfy $y_i\cdot g\ge2\zeta$. For a unit vector $y_i$, the projection $y_i\cdot g$ is standard normal, so $\Pr(y_i\cdot g\ge2\zeta)\ge1/2-2\zeta/\sqrt{2\pi}>0.35$. The expected fraction of entries passing this test therefore exceeds $0.35$. Bounding that fraction by $1$ on the event that it is at least $1/5$, and by $1/5$ otherwise, the event has probability at least $(0.35-1/5)/(1-1/5)>0.18$. Markov's inequality gives $\Pr(\|g\|>10\sqrt k)\le1/100$. Thus $g$ is good with probability greater than $0.17$. Since the entries are closed under the involution, the number of entries with $y_i\cdot(-g)\ge2\zeta$ equals the number with $y_i\cdot g\ge2\zeta$, so good directions are closed under negation.

\emph{Rounding a good direction.} For a good $g$, round each coordinate independently to one of the two adjacent multiples of $\theta$, with probabilities that preserve its mean. Every outcome $w$ satisfies $\|w\|\le(10+\theta)\sqrt k\le11\sqrt k$, so it is enumerated. The coordinate errors are independent with zero mean and absolute value at most $\theta$. For each unit vector $y_i$, the squared projection error $(y_i\cdot(w-g))^2$ therefore has expectation at most $\theta^2$. The expected fraction of entries with projection error larger than $\zeta/2$ in absolute value is at most $4\theta^2/\zeta^2=1/4096$. Some enumerated $w$ thus has at most $s/100$ such large-error entries. Its candidate set contains every entry with $y_i\cdot g\ge2\zeta$ and small error, so it has at least $(1/5-1/100)s$ entries. Since $w$ fails, its maximal matching leaves fewer than $s/16$ candidates, so it contains more than $(1/5-1/100-1/16)s/2$ pairs. Each large-error entry destroys at most one matched pair, so more than $s/25$ pairs have two endpoints with small error. Both endpoints $i,j$ of such a pair satisfy $y_i\cdot g\ge\zeta/2$ and $y_j\cdot g\ge\zeta/2$, and $d(i,\bar j)<\delta$.

\emph{The matching cover.} Call $g$ positive if its first nonzero coordinate is positive. For a good positive $g$, fix the first suitable $w$ in the enumeration and the surviving pairs above. Order the endpoints $i,j$ of each pair by their positions in the list, and put the directed edge $(\bar j,i)$ into $M(g)$. These edges form a matching. Indeed, their heads are distinct candidates, their tails are the partners of distinct candidates, and no candidate is the partner of a candidate, since $y_{\bar j}\cdot w=-y_j\cdot w\le-\zeta$. Every edge satisfies $(y_i-y_{\bar j})\cdot g=y_i\cdot g+y_j\cdot g\ge\zeta$ and $d(\bar j,i)<\delta$. For a good negative $g$, let $M(g)$ consist of the reversed edges of $M(-g)$. For all other $g$, let $M(g)$ be empty. The matchings depend measurably on $g$, have the reversal property and the gap $\zeta$, and satisfy $\E|M(g)|\ge0.17\,s/25>s/150$.

\emph{Applying the chaining theorem.} The vectors $y_i$ are unit vectors with $y_{\bar i}=-y_i$, so they are centered and $\sum_{i<j}\|y_i-y_j\|^2=s\sum_i\|y_i\|^2-\|\sum_iy_i\|^2=s^2$. To make the points distinct, perturb them. Since $k\ge2$, we can choose unit vectors $\hat y_i$ with $\hat y_{\bar i}=-\hat y_i$, all distinct, and $\|\hat y_i-y_i\|\le\eta$ for any $\eta>0$. They are still centered unit vectors. All nonempty matchings have $\|g\|\le10\sqrt k$, so for $\eta\le\zeta/(40\sqrt k)$ every edge keeps a gap of at least $\zeta/2$ for the perturbed points. Theorem~\ref{thm:chaining} gives a chain $i_0,\dots,i_R$ with $R\le C_{\mathrm{ch}}\sqrt{\log s}$ and $\|\hat y_{i_0}-\hat y_{i_R}\|^2\ge c_{\mathrm{ch}}$. Its constants do not depend on $\eta$, so for $\eta$ small enough, also $\|y_{i_0}-y_{i_R}\|^2\ge c_{\mathrm{ch}}/2$. Every hop has $d$-length below $\delta$. The triangle inequalities for $d$ give $d(i_0,i_R)<R\delta$, and~\eqref{eq:unit-distortion} gives $\|y_{i_0}-y_{i_R}\|^2<C_dR\delta$. Hence $c_{\mathrm{ch}}/2<C_dC_{\mathrm{ch}}\sqrt{\log s}\,\delta$, which proves the claimed lower bound on every failing scale.
\end{proof}

\subsection{Rounding by antipodal balls}\label{app:balls}

The rounding assigns sides to antipodal pairs of balls, one round at a time, as in~\cite[Section~4]{ACMM05}. Let $X$ be the set of unassigned signed indices, initially all $2q$ of them, and call an edge of the doubled graph \emph{remaining} if both of its endpoints lie in $X$. The set $X$ stays closed under the antipodal map. Let $V'$ be the volume of the remaining edges.

\paragraph{Zero volume.} If $V'=0$, every remaining edge of positive weight has $d$-length zero. By the triangle inequalities, every connected component of the remaining edges has zero diameter under $d$. Since $d(i,-i)=4$, antipodes lie in distinct components, and the antipodal map pairs the components. Assign opposite sides to paired components, including isolated indices. This cuts no remaining edge, and the rounding ends.

\paragraph{Positive volume.} If $V'>0$, give each $i\in X$ the mass $b_i=\sum_{j\in X}c_{ij}d(i,j)$ of its remaining incidences, so that $\sum_{i\in X}b_i=2V'$ and $b_{-i}=b_i$. With $m=|X|$, make $\lceil64mb_i/V'\rceil$ copies of each $i\in X$, as in the mass replication of~\cite[Section~4.2]{ACMM05}. Antipodes have the same number of copies, so the copies can be paired into entries. Their number $s$ lies between $128m$ and $129m$. Lemma~\ref{lem:separation} gives a set of at least $s/16\ge8m$ separated entries. Let $\mathcal P\subseteq X$ be the set of indices with a copy among them. Since there are at most $m$ such indices, and each ceiling adds at most one copy,
\[
\frac{64m}{V'}\sum_{i\in\mathcal P}b_i\ge8m-|\mathcal P|\ge7m,\qquad\text{so}\qquad\sum_{i\in\mathcal P}b_i\ge\frac{7V'}{64}.
\]
Separation is inherited by the indices: $d(i,-j)\ge\delta$ for all $i,j\in\mathcal P$, where $\delta\ge c_0/\sqrt{\log(258q)}$.

For a radius $t\in(0,\delta/4)$, let $\mathcal B_t$ be the set of $i\in X$ with $d(i,p)\le t$ for some $p\in\mathcal P$. By antipodal symmetry of $d$, $-\mathcal B_t$ is the corresponding ball around $-\mathcal P$. The two balls are disjoint: a common index $i$ would give $p,p'\in\mathcal P$ with $d(p,-p')\le d(p,i)+d(i,-p')\le2t<\delta$. The distance from an index to $\mathcal P$ is $1$-Lipschitz under $d$, by the triangle inequalities. Hence a remaining edge $\{i,j\}$ crosses the boundary of $\mathcal B_t$ only for $t$ in an interval of length at most $d(i,j)$, and similarly for $-\mathcal B_t$. Averaging over $t\in(0,\delta/4)$, the total weight of the remaining edges crossing the two boundaries is at most $2V'/(\delta/4)=8V'/\delta$ on average. This weight is piecewise constant in $t$, with breakpoints among the distances from indices to $\mathcal P$ and $-\mathcal P$. Testing the midpoints of consecutive breakpoints in $(0,\delta/4)$ finds a radius $t$ at which it is at most $8V'/\delta$. Put $\mathcal B_t$ on the positive side and $-\mathcal B_t$ on the negative side, which is consistent with antipodes because the balls are disjoint, and remove both balls from $X$.

The removed indices include $\mathcal P$ and $-\mathcal P$, with total mass at least $7V'/32$. Every removed edge is counted at most twice in this mass, so the volume of the remaining edges decreases by at least $7V'/64$. All masses, distances, and radius comparisons have polynomial bit length. Every round removes at least one antipodal pair, so there are at most $q$ rounds.

\begin{proof}[Proof of Lemma~\ref{lem:signed-det}]
Apply the preprocessing of Section~\ref{app:relaxation}, Lemma~\ref{lem:sdp}, and Lemma~\ref{lem:unit}, then run the rounding above. Consider a doubled edge that is cut by the final assignment. In the first round that assigns one of its endpoints, the edge is remaining. It is not cut if both endpoints enter the same ball, or if that round has zero volume. Otherwise it crosses the boundary of a ball in that round. Hence the cut weight is at most the sum of the boundary weights over the positive-volume rounds. The volume of the remaining edges starts at most $32P^*$ and decreases by a factor of at least $1-7/64$ per positive-volume round, so the total cut weight is at most
\[
\frac{8}{c_0}\sqrt{\log(258q)}\cdot\frac{64}7\cdot32P^*=O(\sqrt{\log q})\,P^*.
\]
The violated weight is half the cut weight. Rescaling the weights and restoring the fixed penalties preserve the approximation factor. Every step runs in polynomial time.
\end{proof}


\begin{thebibliography}{99}

\bibitem{ACMM05}
Amit Agarwal, Moses Charikar, Konstantin Makarychev, and Yury Makarychev.
$O(\sqrt{\log n})$ approximation algorithms for Min UnCut, Min 2CNF Deletion, and directed cut problems.
In \emph{Proceedings of the 37th Annual ACM Symposium on Theory of Computing (STOC 2005)}, pages 573--581. ACM, 2005.
\href{https://doi.org/10.1145/1060590.1060675}{doi:10.1145/1060590.1060675}.

\bibitem{ACN08}
Nir Ailon, Moses Charikar, and Alantha Newman.
Aggregating inconsistent information: Ranking and clustering.
\emph{Journal of the ACM}, 55(5):23:1--23:27, 2008.
\href{https://doi.org/10.1145/1411509.1411513}{doi:10.1145/1411509.1411513}.

\bibitem{AM10}
Nir Ailon and Mehryar Mohri.
Preference-based learning to rank.
\emph{Machine Learning}, \mbox{80(2--3)}:189--211, 2010.
\href{https://doi.org/10.1007/s10994-010-5176-9}{doi:10.1007/s10994-010-5176-9}.

\bibitem{AK16}
Sanjeev Arora and Satyen Kale.
A combinatorial, primal-dual approach to semidefinite programs.
\emph{Journal of the ACM}, 63(2):12:1--12:35, 2016.
\href{https://doi.org/10.1145/2837020}{doi:10.1145/2837020}. Author version: \url{https://www.satyenkale.com/papers/mmw.pdf}.

\bibitem{ARV09}
Sanjeev Arora, Satish Rao, and Umesh Vazirani.
Expander flows, geometric embeddings and graph partitioning.
\emph{Journal of the ACM}, 56(2):5:1--5:37, 2009.
\href{https://doi.org/10.1145/1502793.1502794}{doi:10.1145/1502793.1502794}.

\bibitem{BS87}
Jayaram Bhasker and Sartaj Sahni.
Optimal linear arrangement of circuit components.
In \emph{Proceedings of the 20th Annual Hawaii International Conference on System Sciences}, volume~1, pages 99--111, 1987.
\url{https://www.cise.ufl.edu/~sahni/papers/olacon.pdf}.

\bibitem{BE24}
Marcin Bie\'nkowski and Guy Even.
An improved approximation algorithm for dynamic minimum linear arrangement.
In \emph{41st International Symposium on Theoretical Aspects of Computer Science (STACS 2024)}, volume 289 of \emph{Leibniz International Proceedings in Informatics}, pages 15:1--15:19. Schloss Dagstuhl -- Leibniz-Zentrum f\"ur Informatik, 2024.
\href{https://doi.org/10.4230/LIPIcs.STACS.2024.15}{doi:10.4230/LIPIcs.STACS.2024.15}.

\bibitem{CHKR10}
Moses Charikar, Mohammad Taghi Hajiaghayi, Howard Karloff, and Satish Rao.
$\ell_2^2$ spreading metrics for vertex ordering problems.
\emph{Algorithmica}, 56(4):577--604, 2010.
\href{https://doi.org/10.1007/s00453-008-9191-1}{doi:10.1007/s00453-008-9191-1}.

\bibitem{Den26}
K\"oksal Berkay Denkta\c{s}.
Pivot rounding for tournament arrangements.
Preprint, Zenodo, December 17, 2026.
\href{https://doi.org/10.5281/zenodo.25349310}{doi:10.5281/zenodo.25349310}.

\bibitem{DG77}
Persi Diaconis and Ronald L. Graham.
Spearman's footrule as a measure of disarray.
\emph{Journal of the Royal Statistical Society: Series B (Methodological)}, 39(2):262--268, 1977.
\href{https://doi.org/10.1111/j.2517-6161.1977.tb01624.x}{doi:10.1111/j.2517-6161.1977.tb01624.x}.

\bibitem{EIO02}
Lars Engebretsen, Piotr Indyk, and Ryan O'Donnell.
Derandomized dimensionality reduction with applications.
In \emph{Proceedings of the Thirteenth Annual ACM--SIAM Symposium on Discrete Algorithms (SODA 2002)}, pages 705--712, 2002.
\url{https://www.cs.cmu.edu/~odonnell/papers/eio02.pdf}.

\bibitem{ENRS00}
Guy Even, Joseph (Seffi) Naor, Satish Rao, and Baruch Schieber.
Divide-and-conquer approximation algorithms via spreading metrics.
\emph{Journal of the ACM}, 47(4):585--616, 2000.
\href{https://doi.org/10.1145/347476.347478}{doi:10.1145/347476.347478}.

\bibitem{FL07}
Uriel Feige and James R. Lee.
An improved approximation ratio for the minimum linear arrangement problem.
\emph{Information Processing Letters}, 101(1):26--29, 2007.
\href{https://doi.org/10.1016/j.ipl.2006.07.009}{doi:10.1016/j.ipl.2006.07.009}.

\bibitem{GJS76}
Michael R. Garey, David S. Johnson, and Larry Stockmeyer.
Some simplified NP-complete graph problems.
\emph{Theoretical Computer Science}, 1(3):237--267, 1976.
\href{https://doi.org/10.1016/0304-3975(76)90059-1}{doi:10.1016/0304-3975(76)90059-1}.

\bibitem{GLS81}
Martin Gr\"otschel, L\'aszl\'o Lov\'asz, and Alexander Schrijver.
The ellipsoid method and its consequences in combinatorial optimization.
\emph{Combinatorica}, 1(2):169--197, 1981.
\href{https://doi.org/10.1007/BF02579273}{doi:10.1007/BF02579273}.

\bibitem{JKY25}
Ragesh Jaiswal, Amit Kumar, and Jatin Yadav.
Robust-sorting and applications to Ulam-median.
In \emph{52nd International Colloquium on Automata, Languages, and Programming (ICALP 2025)}, volume 334 of \emph{Leibniz International Proceedings in Informatics}, pages 100:1--100:19. Schloss Dagstuhl -- Leibniz-Zentrum f\"ur Informatik, 2025.
\href{https://doi.org/10.4230/LIPIcs.ICALP.2025.100}{doi:10.4230/LIPIcs.ICALP.2025.100}.

\bibitem{LPR12}
Tynan Lazarus, Anna Payne, and Aquia Richburg.
Analyzing the cost of graphs relative to tournaments.
Manuscript, Summer Undergraduate Mathematical Sciences Research Institute (SUMSRI), Miami University, July 19, 2012.

\bibitem{Lee05}
James R. Lee.
On distance scales, embeddings, and efficient relaxations of the cut cone.
In \emph{Proceedings of the Sixteenth Annual ACM--SIAM Symposium on Discrete Algorithms (SODA 2005)}, pages 92--101, 2005.

\bibitem{OPSSS18}
Neil Olver, Kirk Pruhs, Kevin Schewior, Ren\'e Sitters, and Leen Stougie.
The itinerant list update problem.
In \emph{Approximation and Online Algorithms, 16th International Workshop (WAOA 2018)}, volume 11312 of \emph{Lecture Notes in Computer Science}, pages 310--326. Springer, 2018.
\href{https://doi.org/10.1007/978-3-030-04693-4_19}{doi:10.1007/978-3-030-04693-4\_19}.

\bibitem{PSS11}
Michael J. Pelsmajer, Marcus Schaefer, and Daniel \v{S}tefankovi\v{c}.
Crossing numbers of graphs with rotation systems.
\emph{Algorithmica}, 60(3):679--702, 2011.
\href{https://doi.org/10.1007/s00453-009-9343-y}{doi:10.1007/s00453-009-9343-y}.

\bibitem{RST12}
Prasad Raghavendra, David Steurer, and Madhur Tulsiani.
Reductions between expansion problems.
In \emph{27th IEEE Conference on Computational Complexity (CCC 2012)}, pages 64--73, 2012.
\href{https://doi.org/10.1109/CCC.2012.43}{doi:10.1109/CCC.2012.43}. Full version: \href{https://arxiv.org/abs/1011.2586}{arXiv:1011.2586}.

\bibitem{RR05}
Satish Rao and Andr\'ea W. Richa.
New approximation techniques for some linear ordering problems.
\emph{SIAM Journal on Computing}, 34(2):388--404, 2005.
\href{https://doi.org/10.1137/S0097539702413197}{doi:10.1137/S0097539702413197}.

\bibitem{Sei10}
Hanna Seitz.
\emph{Contributions to the Minimum Linear Arrangement Problem}.
PhD thesis, Heidelberg University, 2010.
\url{https://d-nb.info/1002005167/34}.

\bibitem{She09}
Jonah Sherman.
Breaking the multicommodity flow barrier for $O(\sqrt{\log n})$-approximations to sparsest cut.
In \emph{Proceedings of the 50th Annual IEEE Symposium on Foundations of Computer Science (FOCS 2009)}, pages 363--372. IEEE, 2009.
\href{https://doi.org/10.1109/FOCS.2009.66}{doi:10.1109/FOCS.2009.66}. Full version: \href{https://arxiv.org/abs/0908.1379v1}{arXiv:0908.1379v1}.

\end{thebibliography}
\end{document}